\documentclass[aps,prl,reprint,superscriptaddress,nofootinbib]{revtex4-2}

\usepackage{amsmath,amssymb,mathtools}
\usepackage{bm}
\usepackage{graphicx}
\usepackage[colorlinks=true,linkcolor=blue,citecolor=blue,urlcolor=blue]{hyperref}
\usepackage{orcidlink}
\usepackage{subfigure}
\usepackage{float}
\usepackage{xcolor}

\newcommand{\sect}[1]{\emph{#1}---}
\newcommand{\Tr}{\mathrm{Tr}}
\newcommand{\rs}{\rho_s}
\newcommand{\rf}{\rho_f}
\newcommand{\tsf}{\tau_{sf}}
\newcommand{\tfs}{\tau_{fs}}
\newcommand{\Aw}{A_w}

\newcommand{\covt}[1]{\mathrm{Cov}_{#1}}
\newcommand{\ket}[1]{\lvert #1 \rangle}
\newcommand{\bra}[1]{\langle #1 \rvert}
\newcommand{\braket}[2]{\langle #1 \vert #2 \rangle}
\newcommand{\me}[3]{\langle #1 \vert #2 \vert #3 \rangle}
\newcommand{\Var}{\mathrm{Var}}
\newcommand{\opnorm}[1]{\lVert #1 \rVert_{\infty}}
\newcommand{\id}{\mathbb{I}}
\newcommand{\Fisher}{\mathcal{F}}
\newcommand{\Dpre}{\Delta_{\rs} A}
\newcommand{\Dpost}{\Delta_{\rf} A}
\newcommand{\Dprew}{\Delta^w_{\rs} A}
\newcommand{\Dpostw}{\Delta^w_{\rf} A}

\begin{document}

\title{Quantum Speed Limits for Weak Values}

\author{Andr\'as Grabarits$^{\orcidlink{0000-0002-0633-7195}}$}
\affiliation{Department of Physics and Materials Science, University of Luxembourg, L-1511 Luxembourg, Luxembourg}

\author{Budhaditya Bhattacharjee$^{\orcidlink{0000-0003-1982-1346}}$}
\affiliation{Department of Physics and Materials Science, University of Luxembourg, L-1511 Luxembourg, Luxembourg}

\author{Adolfo~del Campo$^{\orcidlink{0000-0003-2219-2851}}$}
\affiliation{Department of Physics and Materials Science, University of Luxembourg, L-1511 Luxembourg, Luxembourg}
\affiliation{Donostia International Physics Center, E-20018 San Sebasti\'an, Spain}

\date{\today}

\begin{abstract} Quantum speed limits set the maximum rate of change of the expectation value of an observable obtained from strong measurements. A weak measurement followed by post-selection instead probes the weak value of an observable, which depends jointly on the pre- and post-selected states and is amplified by their inverse overlap. We derive weak-value generalizations of the Ehrenfest theorem and of the Mandelstam--Tamm quantum speed limit. The latter is governed by the fluctuations of the observable about its weak value in the post-selected state and is amplified by the inverse overlap of the pre- and post-selected states. The same framework yields a speed limit for the generalized purity, which encodes the pseudo-entropy between pre- and post-selection. Using the symmetric logarithmic derivative, we extend both results to arbitrary open quantum dynamics: the quantum Fisher information replaces the energy dispersion and splits into coherent and incoherent contributions, which post-selection couples through the observable. We illustrate the framework with a driven dissipative qubit, in a setting accessible to current trapped-ion and superconducting-qubit experiments.
\end{abstract}

\maketitle
Quantum mechanics limits the rate at which physical systems change. The Mandelstam--Tamm (MT) bound recasts the time--energy uncertainty relation as a minimal time for a state to evolve into a distinguishable
state, set by the energy dispersion $\Delta E$~\cite{MandelstamTamm1945,AnandanAharonov1990}, while the Margolus--Levitin bound provides a complementary constraint fixed by the mean energy above the ground state~\cite{MargolusLevitin1998}. These quantum speed limits (QSLs) and their extensions to mixed states, open systems, and arbitrary observables underpin metrology, control, computation, and thermodynamics~\cite{GLM2003,Taddei2013,delCampo2013,DeffnerLutz2013,Pires2016,GarciaPintos2022,DeffnerCampbell2017,delCampoUltracold2021}. Their geometric formulations bound the speed of state trajectories in projective Hilbert space through the Fubini--Study metric or quantum Fisher information~\cite{AnandanAharonov1990,BraunsteinCaves1994}.

Mandelstam and Tamm also emphasized the rate of change
of an observable~\cite{MandelstamTamm1945}. This
viewpoint has been revived by recent speed limits for
observable dynamics in classical and quantum systems~\cite{Nicholson2020,GarciaPintos2022,Miao2025}. These
bounds, however, capture only the mean outcome of a
strong measurement, which is fixed by the density
matrix of the system alone. 
Weak measurement and
post-selection instead record a conditioned
signal~\cite{Wheeler1983,Kraus1983,Jacobs2014,JordanSiddiqi2024},
which depends jointly on two states, is normalized by
their overlap, and can become anomalously large when
the two are nearly orthogonal. Its rate therefore lies beyond existing speed
limits and requires their extension to two states.

In a weak measurement~\cite{AAV1988,DresselRMP2014}, a
system is pre-selected in $\ket{\psi_s}$, weakly
coupled to a meter, and post-selected in
$\ket{\psi_f}$. The meter pointer is displaced by the
weak value
\begin{equation}
\Aw=\frac{\me{\psi_f}{A}{\psi_s}}{\braket{\psi_f}{\psi_s}},
\label{eq:wv}
\end{equation}
which can be complex and, for a small overlap
$\braket{\psi_f}{\psi_s}$, lie far outside the
spectrum of $A$~\cite{AAV1988,ABL1964}. The meter records the real part $\mathrm{Re}\,\Aw$
as the operationally relevant signal, whose anomalous
amplification has been harnessed in precision
metrology and
sensing~\cite{HostenKwiat2008,Dixon2009,JordanPRX2014,Kofman2012}, and  as proof of contextuality~\cite{Pusey2014}.
Strikingly, the same overlap also amplifies the
generalized purity, which encodes the pseudo-entropy
between $\ket{\psi_s}$ and
$\ket{\psi_f}$~\cite{Pseudoentropy2021,MollabashiPRL2021,IshiyamaPseudoampl2022,SVDentropy2023,Harper2026}.
The rates of change of the weak value and of the
generalized purity are therefore of fundamental
interest for both the foundations of physics and
quantum metrology. Yet, bounds on these rates
remain completely unexplored.

In this Letter, we establish QSLs for weak values
with general pre- and post-selections $\rs$ and
$\rf$. We show that the rate of
change of the weak value obeys an exact Ehrenfest equation of motion
under unitary dynamics and derive a weak-value
Mandelstam--Tamm bound set by the energy fluctuations of
the pre-selected state and the dispersion of the observable
about its weak value in the post-selected state. The bound is
governed by the inverse overlap of the pre- and post-selected
states, which acts as an amplification factor. Our
formulation further bounds the rate of change of the
generalized purity, which encodes the pseudo-entropy that
generalizes the entanglement entropy to post-selected
ensembles. Both bounds extend to arbitrary quantum
evolution through the symmetric logarithmic derivative, which
generalizes the energy fluctuations known for the unitary case
to the quantum Fisher information. Unlike in strong
measurements, its coherent and incoherent parts remain coupled
through the observable due to the post-selection. The
framework is exemplified in a driven dissipative qubit with
the noise of recent trapped-ion and superconducting-qubit
experiments, where the weak-value rate nearly saturates the
speed limit in the regime of strong amplification.

\sect{Weak Ehrenfest identity and its QSL}
We consider the general case of mixed pre- and post-selected states, $\rs$ and $\rf$, which arise, for instance, under continuous quantum 
measurements~\cite{Gammelmark2013, Tan2015}. 
The weak value of an observable $A$ is then given by its expectation value with respect to the transition matrix $\tsf$,
\begin{equation}
\Aw=\Tr[\tsf A],\qquad\tsf=\frac{\rs\rf}{\Tr[\rs\rf]}.
\label{eq:transition}
\end{equation}
Here, $\tsf$ is unit-trace and reduces to a density matrix at
$\rf\propto\id$. In general, it is neither Hermitian,
$\tsf^{\dagger}=\tfs=\rf\rs/\Tr[\rs\rf]\neq\tsf$, nor positive, and
becomes idempotent when $\rs$ or $\rf$ is pure.
Its second R\'enyi pseudo-entropy generalizes the entanglement
entropy of the post-selected
ensemble~\cite{Pseudoentropy2021,MollabashiPRL2021,IshiyamaPseudoampl2022,SVDentropy2023,Harper2026} and
is associated with the generalized purity of the transition matrix $P_{sf}=\Tr[\tsf\tsf^{\dagger}]$.

For unitary dynamics, $\dot{\rho}_s=-i[H,\rs]$, the
rate of change of the weak value of
Eq.~\eqref{eq:transition} can be written
as~\cite{SM}
\begin{equation}
\frac{\mathrm{d}\Aw}{\mathrm{d}t}
=-i\,\frac{\big\langle[\rf\,\delta\!\Aw,
\delta_{\rs}H]\big\rangle_{\rs}}
{\Tr[\rs\rf]},
\label{eq:weakehrenfest}
\end{equation}
with the ordinary energy fluctuation
$\delta_{\rs}H=H-\langle H\rangle_{\rs}\id,\,
\langle H\rangle_{\rs}=\Tr[\rs H]$, and the generalized
weak-value deviation, $\delta\!\Aw=A-\Aw\id$, where
$\hbar=1$ is set. This relation provides the
weak-value generalization of the Ehrenfest identity.
Accordingly, for trivial post-selection,
$\rf\propto\id$, one recovers the traditional
quantum expectation value in the evolved state of
the system $\rs(t)$, $\Aw=\langle A\rangle_{\rs}$ and
$\delta\!\Aw=\delta_{\rs}A=A-\langle
A\rangle_{\rs}\id$, with the ordinary Ehrenfest
identity $\langle\dot A\rangle_{\rs}
=-i\langle[\delta_{\rs}A,\delta_{\rs}H]\rangle_{\rs}$.
For general $\rf$, on the other hand, $\rf\,\delta\!\Aw$ is not Hermitian. As a result, the Robertson
inequality~\cite{Robertson1929} no longer applies, and
a Mandelstam--Tamm type QSL that depends only on the
pre-selected state cannot be obtained.

The rate of change can instead be bounded using
the Cauchy--Schwarz inequality in the post-selected
state~\cite{SM}, which
yields
\begin{equation}
\left|\frac{\mathrm{d}\Aw}{\mathrm{d}t}\right|
\leq
\frac{\Delta_{\rs}H}{\Tr[\rs\rf]}\Dpostw,
\label{eq:speedlimit}
\end{equation}
where $\Delta_{\rs}H=\Tr[\rs(\delta_{\rs}H)^2]^{1/2}$ is the
conventional energy dispersion in the pre-selected state and
$\Delta^w_{\rf}A=\Tr[\rf\,\delta\!\Aw\,
\delta\!\Aw^{\dagger}]^{1/2}$ is the dispersion of the
observable about its weak value in the post-selected state.
Equation~\eqref{eq:speedlimit} 
generalizes the MT bound to weak values for arbitrary mixed
states $\rs$ and $\rf$. Despite the non-Hermiticity of $\tsf$,
the bound retains the product form of the time--energy
uncertainty relation, combining the energy fluctuations in the
pre-selected state with the fluctuations of the observable
about its weak value in the post-selected state. For trivial post-selection,
$\rf\propto\id$, the operator
$\rf\,\delta\!\Aw$ becomes Hermitian and the Robertson
inequality gives the usual MT bound
$|\langle\dot A\rangle_{\rs}|\leq
2\Delta_{\rs}H\,\Delta_{\rs}A$ with
$\Delta_{\rs}A=\Tr[\rs(\delta_{\rs}A)^2]^{1/2}$. While
this MT bound vanishes when $\rs$ is an eigenstate of
$A$, the weak value can still change, controlled by the dispersion in $\rf$ of Eq.~\eqref{eq:speedlimit}. Conversely, Eq.~\eqref{eq:speedlimit} vanishes for
$\rf A=a\rf$, where the weak value stays at the
eigenvalue $a$ for any dynamics of $\rs$. The post-selection further amplifies this bound through
the inverse overlap $\Tr[\rs\rf]^{-1}$, which remains
finite if $\rs$ and $\rf$ share a common support, e.g., if the condition $\mathrm{rank}(\rs)+\mathrm{rank}(\rf)>\dim\mathcal{H}$ is satisfied. As $\Dpostw$ is finite
for a finite overlap, a divergence can only arise for
$\Tr[\rs\rf]\to0$, providing the dynamical counterpart
of anomalous weak-value
amplification~\cite{HostenKwiat2008,Dixon2009,JordanPRX2014}.  
Inverting Eq.~\eqref{eq:speedlimit} as in the
MT construction gives the minimal time over which
the weak value can change by a prescribed amount
$|\delta\Aw|$,
\begin{equation}
\tau^{w}_{\mathrm{QSL}}
\!=\!
\frac{\Tr[\rs\rf]\,|\delta\Aw|}{\Delta_{\rs}H\,\Dpostw}.
\label{eq:tauQSL}
\end{equation}
While rare post-selections accelerate the conditioned
signal, with a speed-up that scales linearly with the
inverse overlap, this comes at the cost of fewer recorded
events~\cite{FerrieCombes2014}.

The minimal possible time is achieved when the bound
is saturated. For pure pre- and
post-selection, $\rs=\ket{\psi_s}\bra{\psi_s}$ and
$\rf=\ket{\psi_f}\bra{\psi_f}$, the inequality tightens to
$|\mathrm{d}\Aw/\mathrm{d}t|\leq\Delta_{\rs}H\,\Dpostw/
|\braket{\psi_f}{\psi_s}|$, which can be saturated under the
alignment of the energy fluctuation with the weak-value
deviation in the post-selected state,
$\delta_{\rs}H\ket{\psi_s}\propto
\delta\!\Aw^{\dagger}\ket{\psi_f}$. 
For mixed states, however, saturation requires generalized alignment conditions and, in general, a more refined form of the speed limit, as shown in~\cite{SM}.

\sect{Transition-matrix purity}
In the presence of post-selection, it is essential to characterize the information content in the transition matrix, which can be considered as a non-Hermitian density matrix \cite{Reznik1995,Brody2014,Harper2026}. To this end, a key ingredient is the generalized transition-matrix purity, encoding the pseudo-entropy of the pre/post-selected pair \cite{Pseudoentropy2021,MollabashiPRL2021,IshiyamaPseudoampl2022,SVDentropy2023,Harper2026},  
\begin{equation}
P_{sf}=\Tr[\tsf\tsf^{\dagger}]
=\frac{\Tr[\rs^2\rf^2]}{\Tr[\rs\rf]^2}.
\label{eq:purity}
\end{equation}
The transition-matrix purity reduces to the pre-selected purity
$\Tr[\rs^2]$ for trivial post-selections, $\rf\propto\id$, but otherwise breaks the most
basic density-matrix constraints, free to exceed unity and to vary in time even under unitary evolution. As the purity is itself the weak value of the state-dependent observable $\tsf^\dagger$, its rate of change can similarly be bounded by the Cauchy--Schwarz inequality as
(Supplemental Material~\cite{SM}),
\begin{equation}
\big|\dot P_{sf}\big|
\leq
\frac{4\,\Delta_{\rs}H}{\Tr[\rs\rf]}\,
\sqrt{P_{sf}}\,\bigl(1+\sqrt{P_{sf}}\bigr).
\label{eq:Pbound}
\end{equation}
This rate is governed by the same energy scale
$\Delta_{\rs}H$, but the overlap now amplifies it at
most as $\Tr[\rs\rf]^{-2}$, given that
$P_{sf}\leq\Tr[\rs\rf]^{-1}$. The analogue of the
unitary invariance of $\Tr[\rs^2]$ is recovered for
$[H,\rf]=0$, where $P_{sf}$ is conserved at all
times. For $[\rs(0),\rf]=0$, by contrast, its
rate of change vanishes initially for any $H$,
and $P_{sf}$ departs from $P_{sf}(0)$ quadratically
in time~\cite{SM}. Similar to the weak value, inverting the bound turns this rate into a transition-matrix purity speed
limit
\begin{equation}
T_{sf}
=
\frac{\Tr[\rs\rf]\,|\delta P_{sf}|}
{4\Delta_{\rs}H\,\sqrt{P_{sf}}\bigl(1+\sqrt{P_{sf}}\bigr)},
\label{eq:Tsf}
\end{equation}
which constrains the minimal time over which the
purity can change by a prescribed amount
$|\delta P_{sf}|$, also encoding the variation of the overlap amplification. Similarly to the weak-value QSL, saturation can only be achieved for a more elaborate bound, as detailed in~\cite{SM}.

\sect{Speed limit for arbitrary dynamics}
We now extend the bound to arbitrary CPTP processes by replacing the commutator in the weak Ehrenfest identity
Eq.~\eqref{eq:weakehrenfest} with the anticommutator of the symmetric logarithmic
derivative
(SLD)~\cite{Helstrom1976,BraunsteinCaves1994}, $L$,
defined by $\dot{\rho}_s=\tfrac12\{L,\rs\}$ with
$\Tr[\rs L]=0$. In this setup, the Hamiltonian
energy fluctuations are also generalized to the quantum
Fisher information, given by the variance of the SLD
in the pre-selected state,
$\Fisher_{\rs}=\Tr[\rs L^2]$. The corresponding weak-value
rate also takes a form analogous to the unitary case, Eq.~\eqref{eq:weakehrenfest},
\begin{equation}
\frac{\mathrm{d}\Aw}{\mathrm{d}t}
=\frac{\Tr[\rs\{L,\rf\,\delta\!\Aw\}]}{2\Tr[\rs\rf]}.
\label{eq:SLDexact}
\end{equation}
Accordingly, the same Cauchy--Schwarz estimate can be
applied, resulting in the bound
(see~\cite{SM} for the derivation),
\begin{equation}
\left|\frac{\mathrm{d}\Aw}{\mathrm{d}t}\right|
\!\leq\!
\frac{\sqrt{\Fisher_{\rs}}}{2\Tr[\rs\rf]}
\Dpostw.
\label{eq:SLDbound}
\end{equation}
While the weak-value dispersion $\Dpostw$ remains
unchanged, the energy dispersion $\Delta_{\rs}H$ is
replaced by $\tfrac12\sqrt{\Fisher_{\rs}}$, with
$\Fisher_{\rs}$ the quantum Fisher information. 
This bound is tighter even for unitary
dynamics, for which
$\tfrac14\Fisher_{\rs}
=\sum_{i,j}p_i\Big(\frac{p_j-p_i}{p_i+p_j}\Big)^{2}|H_{ij}|^2
\leq(\Delta_{\rs}H)^2$
with the eigenvalues $p_i$ and the matrix
elements $H_{ij}$ in the eigenbasis of
$\rs=\sum_i\,p_i|i\rangle\langle i|$ with equality holding for pure $\rs$ \cite{Uhlmann1992,BraunsteinCaves1994,Taddei2013,Toth2014}. The same replacement in Eq.~\eqref{eq:tauQSL} provides the minimal time for arbitrary dynamics,
\begin{equation}
\tau^{w}_{\mathrm{QSL}}
\!=\!\frac{2\Tr[\rs\rf]\,|\delta\Aw|}
{\sqrt{\Fisher_{\rs}}\,
\Dpostw}.
\label{eq:tauQSLsld}
\end{equation}
Saturation for pure pre- and post-selection is also
analogous to the unitary case, with the SLD replacing
the Hamiltonian, $L\ket{\psi_s}\propto
\delta\!\Aw^{\dagger}\ket{\psi_f}$, which gives back
the unitary alignment condition for
$L\ket{\psi_s}=-2i\,\delta_{\rs}H\ket{\psi_s}$~\cite{SM},
while a similar tighter bound can also be saturated
for mixed states.

The purity bound of Eq.~\eqref{eq:Pbound}
is generalized by the same replacement of the energy
fluctuations with the Fisher information. As shown in~\cite{SM} for arbitrary dynamics with the SLD, one thus finds,
\begin{equation}
\big|\dot P_{sf}\big|
\leq
\frac{2\sqrt{\Fisher_{\rs}}}{\Tr[\rs\rf]}\,
\sqrt{P_{sf}}\,\bigl(1+\sqrt{P_{sf}}\bigr).
\label{eq:PboundSLD}
\end{equation}
As for the weak value, this bound is tighter even for
unitary dynamics, and the minimal time of
Eq.~\eqref{eq:Tsf} is modified accordingly.

\sect{Coherent and incoherent dynamics}
Similarly to the case of ordinary expectation values, QSLs for weak values can also be decomposed into coherent and incoherent parts of the evolution~\cite{GarciaPintos2022}. In the instantaneous eigenbasis of the pre-selected state,
$\rs=\sum_jp_j\ket{j}\bra{j}$, both the SLD and
the observable split into off-diagonal and diagonal parts as $L=L_C+L_I$ and $A=A_C+A_I$, with
$A_C=\sum_{j\neq k}A_{jk}\ket{j}\bra{k}$ and
$A_I=\sum_jA_{jj}\ket{j}\bra{j}$, where
$A_{jk}=\bra{j}A\ket{k}$. The off-diagonal part of
the SLD, $L_C=\sum_{j\neq k}\tfrac{2\bra{j}\dot\rs\ket{k}}
{p_j+p_k}\ket{j}\bra{k}$, represents the coherent
evolution that changes only the eigenvectors and
preserves the entropy of $\rs$ as in the unitary case.
The diagonal part, $L_I=\sum_j(\dot p_j/p_j)\ket{j}\bra{j}$,
corresponds to the incoherent contribution for which both the
eigenvalues $p_j$ and thus the entropy of $\rs$ vary in time. As these two SLD contributions are orthogonal under $\rs$,
$\Tr[\rs L_CL_I]=0$, the quantum Fisher information decomposes analogously, $\Fisher_{\rs}=\Fisher_C+\Fisher_I$. Here,
$\Fisher_C=\Tr[\rs L_C^2]=2\!\sum_{j\neq k}
|\bra{j}\dot{\rho}_s\ket{k}|^2/(p_j+p_k)$ plays the role of
the energy fluctuations in the time--energy uncertainty
relation, while $\Fisher_I=\Tr[\rs L_I^2]=\sum_j\dot p_j^{\,2}/p_j$
is the classical Fisher information of the
eigenvalues $p_j$ governing the time--information
uncertainty relation~\cite{Nicholson2020,GarciaPintos2022}.
As the weak-value rate is linear in the SLD, Eq.~\eqref{eq:SLDexact}, the coherent-incoherent split can also be applied to the observable evolution, $\mathrm
d\Aw/\mathrm dt=\dot A_{w,C}+\dot A_{w,I}$, where
$\dot A_{w,X}$ is given by Eq.~\eqref{eq:SLDexact} with
$L$ replaced by $L_X$ for $X=C,I$~\cite{SM}. Using the bound in Eq.~\eqref{eq:SLDbound} separately for
$\dot A_{w,C}$ and $\dot A_{w,I}$,
$|\dot A_{w,X}|\leq\sqrt{\Fisher_X}\,
\Dpostw/(2\Tr[\rs\rf])$, one finds~\cite{SM},
\begin{equation}
\left|\frac{\mathrm{d}\Aw}{\mathrm{d}t}\right|
\leq\frac{\sqrt{\Fisher_C}+\sqrt{\Fisher_I}}
{2\Tr[\rs\rf]}\,\Dpostw,
\label{eq:cohinc}
\end{equation}
with the same dispersion of the full observable in
both parts. Post-selection thus couples the coherent and incoherent parts through the observable, as neither this dispersion nor the weak value itself can be split for a non-Hermitian
$\tsf$, as $[\rs,\rf]\neq0$.
The corresponding speed limit combines the coherent
and incoherent minimal times as
$[(\tau^{w,C}_{\mathrm{QSL}})^{-1}
+(\tau^{w,I}_{\mathrm{QSL}})^{-1}]^{-1}$ and is thus
governed by the faster part of the evolution, with
$\tau^{w,C}_{\mathrm{QSL}}$ and
$\tau^{w,I}_{\mathrm{QSL}}$ following from the separate
bounds as in Eq.~\eqref{eq:tauQSLsld}.

For commuting $\rs$ and $\rf$, on the other hand, $\rf$
is also diagonal in the eigenbasis of the pre-selected
state, which implies the full separation of both the
dispersions and the speed limits,
$|\dot A_{w,X}|\leq\sqrt{\Fisher_X}\,
\Delta^w_{\rf}A_X/(2\Tr[\rs\rf])$
with $X=C,I$~\cite{SM}. Here,
$\Delta^w_{\rf}A_C=\Tr[\rf A_C^2]^{1/2}$ and
$\Delta^w_{\rf}A_I=\Tr[\rf(A_I-\Aw\id)^2]^{1/2}$ are the
coherent and incoherent parts of the dispersion in the
post-selected state. These satisfy
$(\Dpostw)^2=(\Delta^w_{\rf}A_C)^2
+(\Delta^w_{\rf}A_I)^2$, as the cross terms of $A_C$ and
$A_I$ vanish for diagonal $\rf$.

Similarly, the rate of change of the transition-matrix
purity is linear in the SLD and therefore decomposes as
$\dot P_{sf}=\dot P_{sf,C}+\dot P_{sf,I}$. For
$[\rs,\rf]\neq 0$, both parts contribute and obey the
bound of Eq.~\eqref{eq:PboundSLD} with $\Fisher_{\rs}$
replaced by $\Fisher_X$ for $X=C,I$. For
$[\rs,\rf]=0$, the coherent part vanishes,
$\dot P_{sf,C}=0$, and the full separation is recovered
with the purity changing only through the incoherent part
of the evolution (see~\cite{SM} for details).

\sect{Demonstration on the driven dissipative qubit}
Next, we demonstrate the framework on a driven
dissipative qubit. For the dynamics, we consider the
general dephasing master equation as realized in
several experiments
\begin{eqnarray}
\dot{\rho}_s&=&-i\tfrac{\Omega}{2}\big[\sigma_y,\rs\big]
-\gamma_y(t)\big[\sigma_y,[\sigma_y,\rs]\big]\nonumber\\
&&-\kappa_z\big[\sigma_z,[\sigma_z,\rs]\big],
\label{eq:qubitME}
\end{eqnarray}
describing the noise-averaged density matrix with
$\kappa_z$ the strength of the white noise of the
qubit frequency and
$\gamma_y(t)=\tfrac{\kappa_y}{4}\big(1-e^{-t/\tau_c}\big)$
that of the colored noise of the driving amplitude
with strength $\kappa_y$ and correlation time
$\tau_c$~\cite{Chenu2017}. The driving noise can be engineered with tailored
spectra in trapped ions and superconducting
qubits~\cite{Soare2014,Vlachos2022}, while the
frequency noise arises from intrinsic dephasing and from
the weak dispersive readout of $\sigma_z$ in weak-value
measurements~\cite{Groen2013,Monroe2021,CampagneIbarcq2014,Tan2015}.
Following these experiments, we monitor $A=\sigma_z$
through the same readout and post-select in
$\rf=\ket{+}\bra{+}$, keeping the weak value real as the
state rotates in the $xz$ plane. The initial state
$\rs(0)=\tfrac12\id+(\tfrac12-p_0)\sigma_z$
generally accounts for both pure and mixed states
of the various implementations~\cite{Soare2014,Monroe2021,CampagneIbarcq2014,Tan2015}.

\begin{figure}[t]
\includegraphics[width=\columnwidth]{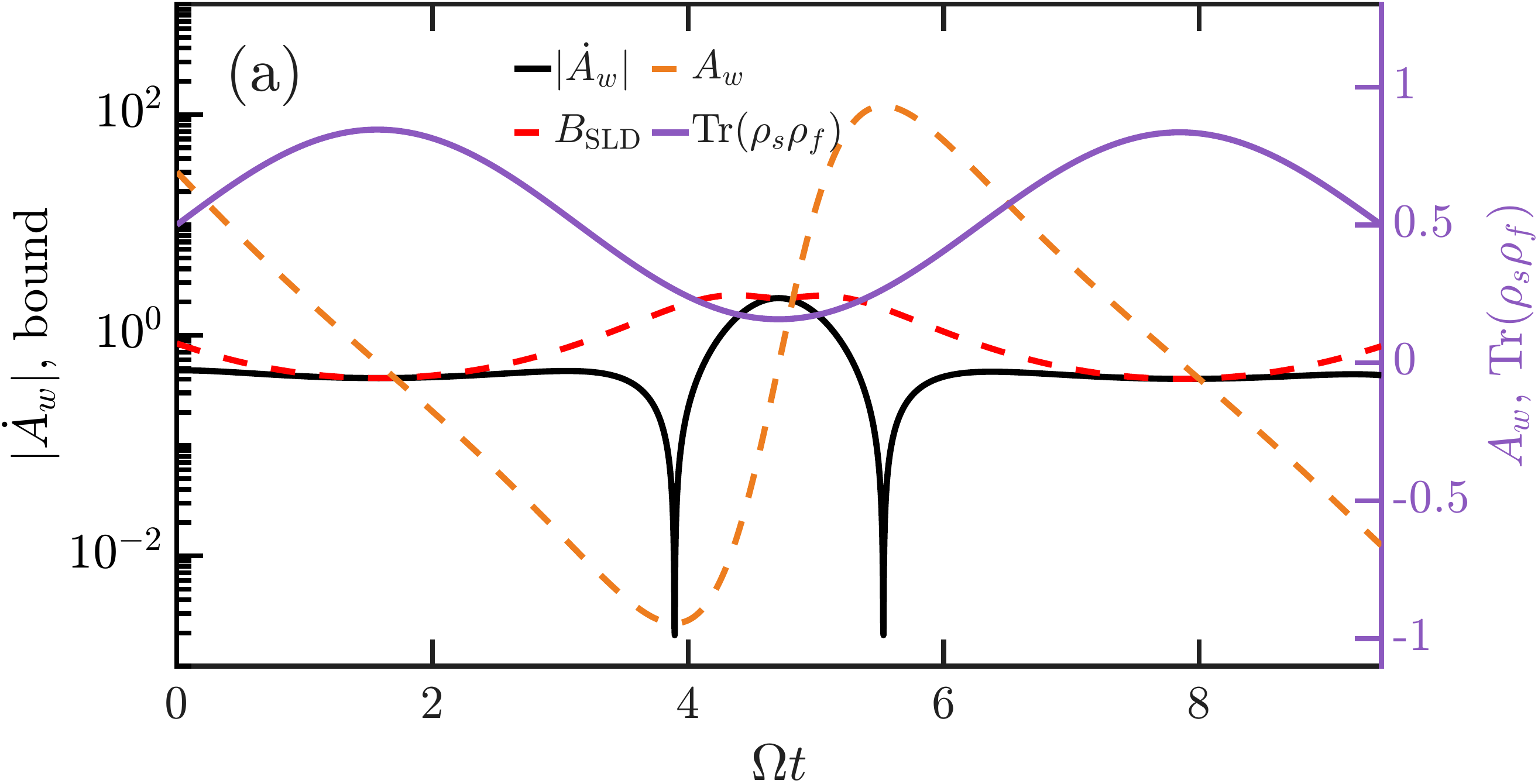}\\
\includegraphics[width=\columnwidth,trim={-51 0 -107 0},clip]{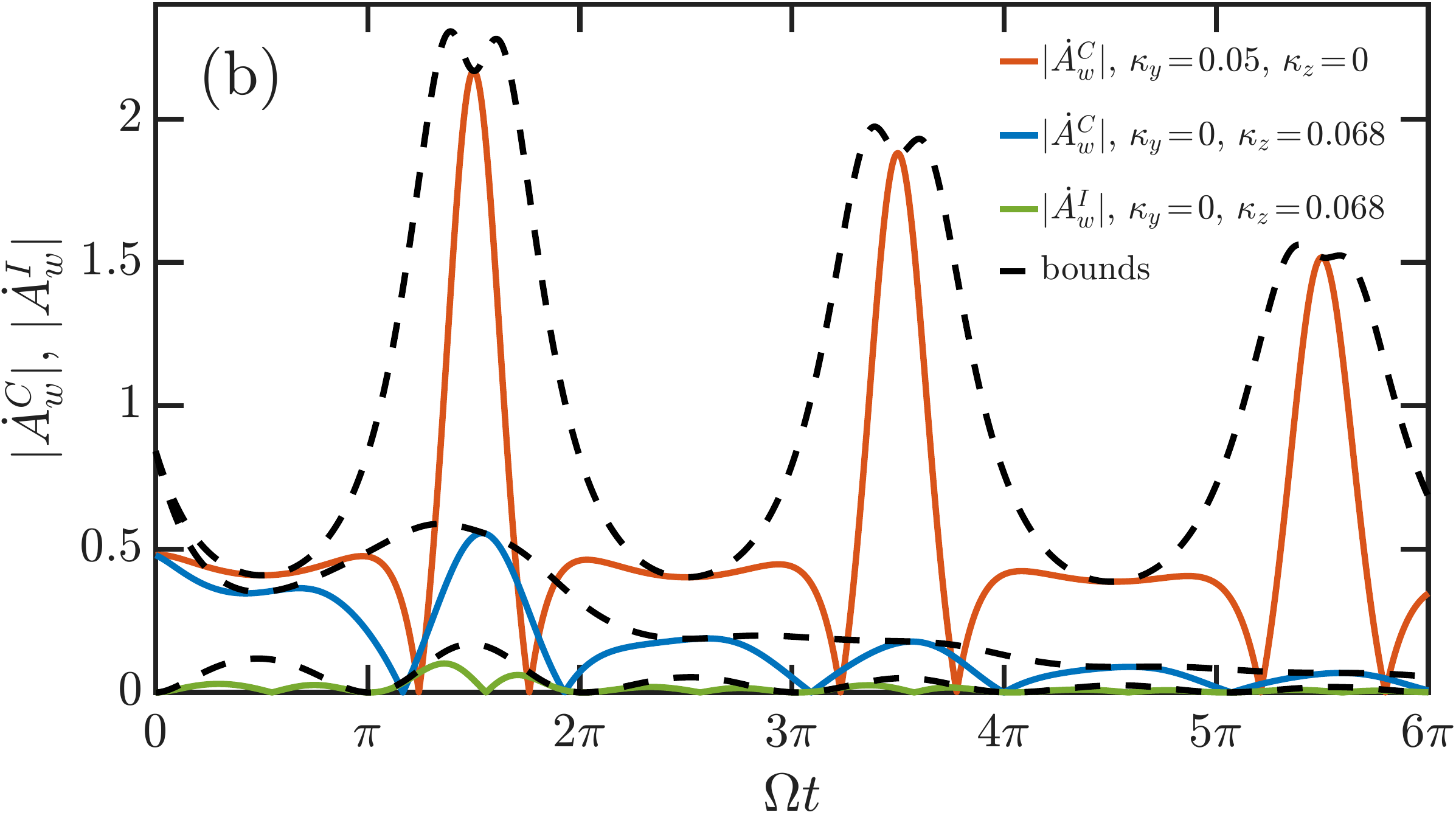}
\caption{Weak-value rates of the driven dissipative qubit for
$A=\sigma_z$, $\rf=\ket{+}\bra{+}$ and
$p_0=0.154$~\cite{CampagneIbarcq2014}, in units of $\Omega$.
(a) Weak-value rate $|\mathrm{d}\Aw/\mathrm{d}t|$ and
its SLD bound $B_{\rm SLD}$ for the colored driving noise
$\kappa_y=0.05$ and $\Omega\tau_c=50$~\cite{Soare2014}, with
$A_w$ and $\Tr[\rs\rf]$ on the right axis. (b) Coherent and
incoherent rates (solid) and their bounds (dashed) for
the driving noise of (a) and the frequency noise
$\kappa_z=0.068$~\cite{Tan2015} with the incoherent rate staying negligibly small for the former, $2.1\times10^{-2}$.}
\label{fig:qubit}
\end{figure}

Parametrizing the averaged state as
$\rs=\tfrac12\big[\id+w\,(\sin\theta\,\sigma_x
+\cos\theta\,\sigma_z)\big]$, the Bloch vector
remains in the $xz$ plane, rotating and contracting
from $\theta(0)=0$ and $w(0)=1-2p_0$ as
$\dot\theta=\Omega-2\kappa_z\sin2\theta$ and
$\dot w=-4w\big(\gamma_y+\kappa_z\sin^2\theta\big)$,
resulting in the weak value $\Aw=\frac{w\cos\theta}{1+w\sin\theta}$ (see~\cite{SM} for more details).
The rate of change of the weak value is then given by
\begin{eqnarray}
\frac{\mathrm{d}\Aw}{\mathrm{d}t}=-\,w\,\frac{\Omega(w+\sin\theta)
+4\cos\theta\,(\gamma_y-\kappa_zw\sin\theta)}
{(1+w\sin\theta)^2},\nonumber
\end{eqnarray}
while the rotation and the contraction of the Bloch
vector give the coherent and incoherent parts of the
SLD Fisher information
$\Fisher_C\!=\!w^2\big(\Omega-2\kappa_z\sin2\theta\big)^2$ and
$\Fisher_I\!=\!\frac{16w^2\big(\gamma_y
+\kappa_z\sin^2\theta\big)^2}{1-w^2}$. Together with
the dispersion $\Dpostw=\sqrt{1+\Aw^2}=\sqrt{P_{sf}}$, they determine the bound of Eq.~\eqref{eq:SLDbound}
and those of its coherent and incoherent parts, obtained
with $\Fisher_{\rs}$ replaced by $\Fisher_C$ and
$\Fisher_I$~\cite{SM}. The post-selection probability
$(1+w\sin\theta)/2$ and $\Aw$ thus fix $w$ and $\theta$, and
hence all bounds.

Figure~\ref{fig:qubit}(a) shows the weak-value rate
under the colored driving noise of~\cite{Soare2014},
starting from the mixed state
of~\cite{CampagneIbarcq2014}. It oscillates with the
driving period while the Bloch vector barely
contracts, and vanishes at the extrema of the weak
value, where the SLD bound remains finite and does not
follow it down.
As the overlap with the post-selection decreases, the
rate peaks and reaches the bound at $\sin\theta=-1$
up to the small incoherent part of the Fisher
information, $\Fisher_I\ll\Fisher_C$, with $\Aw=0$ and
$\Dpostw=1$. Panel~(b) shows the coherent and incoherent
contributions for this driving noise and for the
frequency noise $\kappa_z=0.068$ of the dispersive
readout~\cite{Tan2015}. The coherent rates reach
their SLD bounds at $\sin\theta=\pm1$ and remain below
them in between. At the minima of the overlap, the
coherent rate peaks under the driving noise and decreases
only slowly over several periods, while under the
frequency noise it is suppressed already in the first
period, with an incoherent rate being around $5$ times
smaller than the coherent one.

\sect{Discussion}
We have shown that the weak value, which is the
object operationally recorded in a weak
measurement, obeys an exact Ehrenfest identity
and a quantum speed limit of its own. It inherits
the time--energy and time--information content of the
standard QSLs, but multiplied by a conditioning
amplification that diverges only when the pre- and
post-selected states become orthogonal. The
bound combines the energy dispersion in the
pre-selected state with the weak-value-centered
dispersion of the observable in the post-selected
state, as a speed-limit imprint of the two-state-vector
structure~\cite{ABL1964,AAV1988}. The transition-matrix
purity, which encodes the pseudo-entropy between
the pre- and post-selected states, obeys the same
speed-limit structure, yet it can exceed unity and
vary under unitary evolution. The symmetric
logarithmic derivative extends both bounds to
arbitrary open quantum evolution, where post-selection
couples the coherent and incoherent contributions
through the observable. In a driven dissipative
qubit with the parameters of current trapped-ion and
superconducting-qubit experiments, the bound is nearly saturated at the minima of the overlap, where the
amplification is the strongest.

Open directions include a Margolus--Levitin
counterpart based on the mean weak
energy~\cite{MargolusLevitin1998}, the trade-off
between bandwidth and statistics in weak-value
metrology~\cite{JordanPRX2014,SchwartzmanNowik2024,LostaglioKD2023},
continuous-measurement and feedback
settings~\cite{GarciaPintosContinuous2019}, and
measurement-altered
criticality~\cite{MurcianoPRX2023,LeePRXQuantum2023,GarrattPRX2023}.
More broadly, replacing the density matrix by the
transition matrix extends quantum speed limits to
post-selected dynamics, with the post-selection
amplifying the rates only through the inverse
overlap.

{\it Acknowledgements.---}
This work is supported by the Luxembourg National Research Fund under Grant Nos.\ C24/MS/18940482/STAOpen and CC25/MS/19559370/FastQOPT. AdC acknowledges the Basque Government's BERC and the Severo Ochoa Centre of Excellence Programmes (CEX2024-001491-S, funded by MICIU/AEI/10.13039/501100011033). 

\bibliographystyle{apsrev4-2}
\bibliography{local}

\newpage

\clearpage

\section{End Matter}

\sect{Purity dynamics in the driven dissipative qubit}
For the same setup as in the main text, with the
dynamics of Eq.~\eqref{eq:qubitME}, $A=\sigma_z$ and
$\rf=\ket{+}\bra{+}$, the transition-matrix purity of
Eq.~\eqref{eq:purity} reduces to
$P_{sf}=\bra{+}\rs^2\ket{+}/\bra{+}\rs\ket{+}^2$.
Substituting $\id=\ket{+}\bra{+}+\ket{-}\bra{-}$ and
$\sigma_z\ket{+}=\ket{-}$ gives
\begin{eqnarray}
P_{sf}&=&1+\frac{|\bra{-}\rs\ket{+}|^2}{\bra{+}\rs\ket{+}^2}
\nonumber\\
&=&\frac{1+w^2+2w\sin\theta}{(1+w\sin\theta)^2}=1+A_w^2,
\end{eqnarray}
with $\bra{+}\rs\ket{+}=(1+w\sin\theta)/2$ and
$\bra{-}\rs\ket{+}=w\cos\theta/2$. This relation holds
for pure post-selection of a qubit and an observable
with vanishing mean and unit variance in the
post-selected state, and the purity is free to exceed
unity whenever $A_w\neq0$. As $P_{sf}$ depends on $\rs$
only through $w$ and $\theta$, its coherent and
incoherent rates follow from the rotation and the
contraction,
\begin{eqnarray}
\dot P_{sf,C}&=&-\frac{2w^2\cos\theta\,(w+\sin\theta)
(\Omega-2\kappa_z\sin2\theta)}{(1+w\sin\theta)^3},
\nonumber\\
\dot P_{sf,I}&=&-\frac{8w^2\cos^2\theta\,
(\gamma_y+\kappa_z\sin^2\theta)}{(1+w\sin\theta)^3},
\end{eqnarray}
\begin{figure}[h]
\centering
\includegraphics[width=0.93\columnwidth]{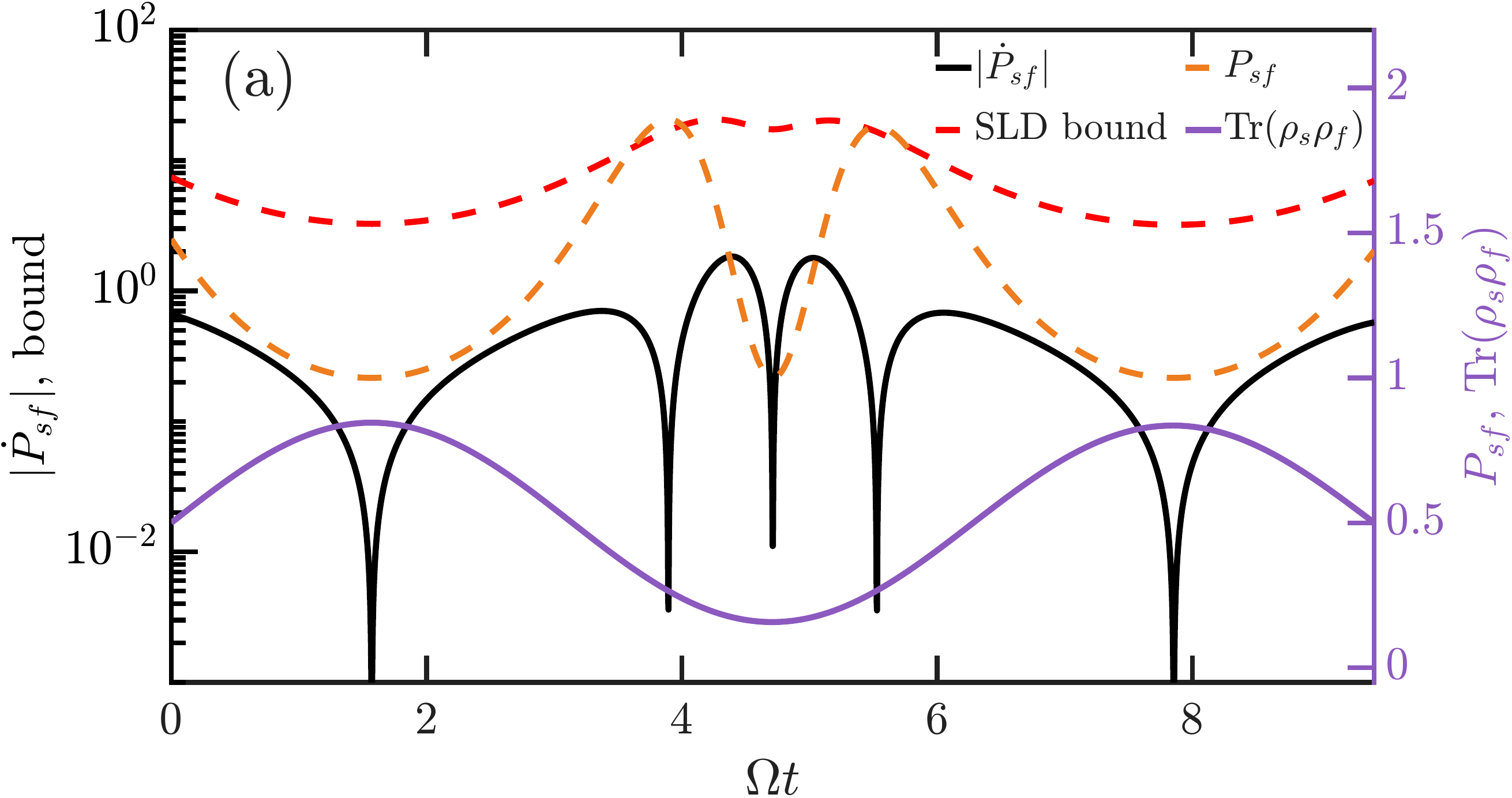}\\
\includegraphics[width=0.93\columnwidth,trim={-23 0 -90 0},clip]{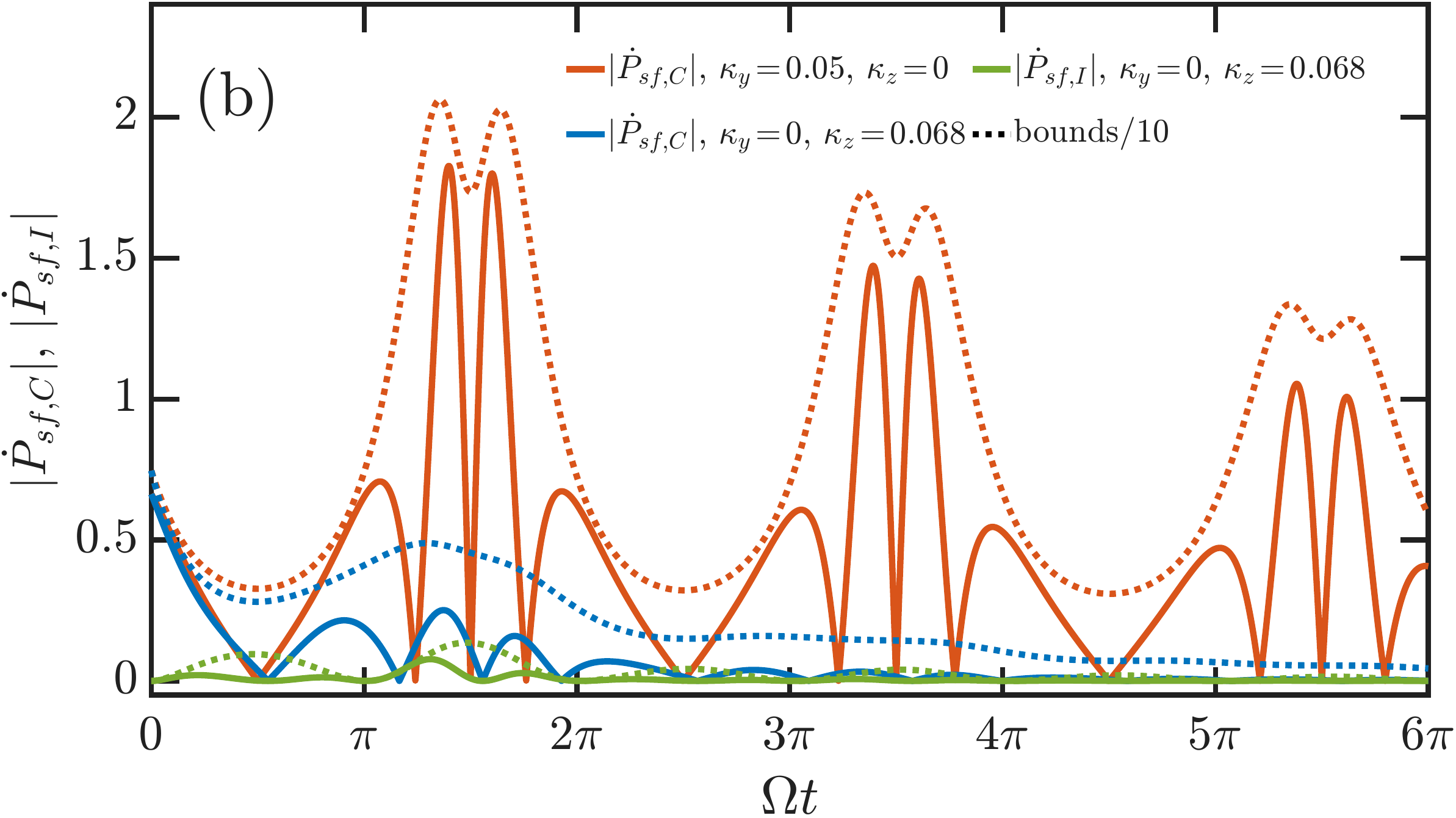}
\caption{Transition-matrix purity of the driven
dissipative qubit for the same parameters as
Fig.~\ref{fig:qubit}. (a) Purity rate $|\dot P_{sf}|$
and its SLD bound for the colored driving noise
of~\cite{Soare2014}, with $P_{sf}$ and $\Tr[\rs\rf]$ on
the right axis, the bound staying an order of
magnitude above the rate. (b) Coherent and incoherent
purity rates (solid) and their bounds rescaled by
$1/10$ (dotted) for the driving noise of (a) and the
frequency noise of~\cite{Tan2015}.}
\label{fig:purity}
\end{figure}
where the incoherent rate stays below zero, the
contraction only lowering the purity, while the
coherent rate changes sign with the rotation. With $\Tr[\rs\rf]=(1+w\sin\theta)/2$, the bound of Eq.~\eqref{eq:PboundSLD} and its coherent and incoherent split become
\begin{eqnarray}
|\dot P_{sf,X}|\le\frac{4\sqrt{\Fisher_X}}{1+w\sin\theta}
\sqrt{P_{sf}}\big(1+\sqrt{P_{sf}}\big),
\end{eqnarray}
with
$\Fisher_C=w^2\big(\Omega-2\kappa_z\sin2\theta\big)^2$ and
$\Fisher_I=16w^2\big(\gamma_y+\kappa_z\sin^2\theta\big)^2/(1-w^2)$
from the main text, and $\Fisher_{\rs}=\Fisher_C+\Fisher_I$ bounding the full
rate.

Figure~\ref{fig:purity}(a) shows the purity rate under
the colored driving noise of Fig.~\ref{fig:qubit}(a).
For $\kappa_z=0$ the rotation is uniform,
$\theta=\Omega t$, with $\Fisher_C=\Omega^2w^2$ and
$\Fisher_I=16\gamma_y^2w^2/(1-w^2)$, and the bounds
become
\begin{eqnarray}
|\dot P_{sf,C}|&\le&\frac{4\Omega w}{1+w\sin\Omega t}
\sqrt{P_{sf}}\big(1+\sqrt{P_{sf}}\big),
\\
|\dot P_{sf,I}|&\le&\frac{16\gamma_y w}
{\sqrt{1-w^2}\,(1+w\sin\Omega t)}\sqrt{P_{sf}}\big(1+\sqrt{P_{sf}}\big).\nonumber
\end{eqnarray}
The rate vanishes where $A_w=0$, at which the purity
returns to unity, and at the extrema of the weak value,
where the purity reaches its maxima
$P_{sf}\approx1.9$. As the SLD bound stays about an order
of magnitude above the rate, we show the bound rescaled by a factor of $1/10$. It follows its
amplification as the overlap with the post-selection
drops near $\Omega t=3\pi/2$. Panel~(b) shows the
coherent and incoherent purity rates for this driving
noise and for the frequency noise of~\cite{Tan2015}.
For $\kappa_y=0$, with
$\Fisher_C=w^2(\Omega-2\kappa_z\sin2\theta)^2$ and
$\Fisher_I=16\kappa_z^2w^2\sin^4\theta/(1-w^2)$, the bounds
become
\begin{eqnarray}
|\dot P_{sf,C}|&\le&\frac{4w\,|\Omega-2\kappa_z\sin2\theta|}
{1+w\sin\theta}\sqrt{P_{sf}}\big(1+\sqrt{P_{sf}}\big),\\
|\dot P_{sf,I}|&\le&\frac{16\kappa_z w\sin^2\theta}
{\sqrt{1-w^2}\,(1+w\sin\theta)}\sqrt{P_{sf}}\big(1+\sqrt{P_{sf}}\big).\nonumber
\end{eqnarray}
Under the driving noise, the coherent rate keeps its
double peaks over several periods. In contrast, under
the frequency noise it is suppressed already in the
first period, while the incoherent rate only lowers the
purity.

\clearpage
\onecolumngrid
\begingroup
\renewcommand{\Tr}{\operatorname{Tr}}
\renewcommand{\Dpre}{\Delta^w_{\rs} A}
\renewcommand{\Dpost}{\Delta^w_{\rf} A}
\renewcommand{\Dprew}{\Delta_{\rs} \Aw}
\renewcommand{\Dpostw}{\Delta_{\rf} \Aw}
\newcommand{\brakett}[3]{\langle #1 \vert #2 \vert #3 \rangle}
\setcounter{secnumdepth}{2}
\setcounter{section}{0}
\setcounter{equation}{0}
\setcounter{figure}{0}
\renewcommand{\theequation}{S\arabic{equation}}
\renewcommand{\thefigure}{S\arabic{figure}}
\renewcommand{\theHequation}{S\arabic{equation}}
\renewcommand{\theHsection}{S\arabic{section}}
\begin{center}
{\large\bfseries Supplemental Material:\\
Quantum Speed Limits for Weak Values\par}
\end{center}
\vspace{1.5\baselineskip}

\noindent The weak measurement protocol and the meter
readout are introduced in Sec.~\ref{SM:sm:protocol}.
Section~\ref{SM:sm:cs} derives the weak Ehrenfest
identity and the bound on the weak-value rate for unitary
dynamics of pure and mixed states, together with its
tightness. Section~\ref{SM:sm:purity} treats the dynamics
and the speed limit of the transition-matrix purity.
Sections~\ref{SM:sm:sld} and~\ref{SM:sm:SLDcohinc} extend the
weak-value bound to arbitrary dynamics and to its
coherent and incoherent parts, and Sec.~\ref{SM:sm:SLDP}
does the same for the purity. Sections~\ref{SM:sm:qubitWV}
and~\ref{SM:sm:qubitP} provide the details for the driven
dissipative qubit. Equations of the main text are cited
by their number, while equations of this document have
the prefix S. We set $\hbar=1$ throughout.

\section{Weak measurement protocol and the meter readout}
\label{SM:sm:protocol}
We follow the Aharonov--Albert--Vaidman protocol~\cite{AAV1988} to introduce weak values. A system $S$ and a meter (pointer) $M$ share the Hilbert space $\mathcal{H}=\mathcal{H}_S\otimes\mathcal{H}_M$. The pointer observable is $\hat q$ with conjugate $\hat p$, $[\hat q,\hat p]=i$. The meter is prepared in a Gaussian state
\begin{equation}
\ket{\phi}=\int\mathrm{d}q\,\phi(q)\ket{q},\qquad \phi(q)=\frac{1}{(2\pi\Delta^2)^{1/4}}\,e^{-q^2/4\Delta^2}.
\end{equation}
Denoting the state of the system by $\ket{\psi_s}$, we assume an initial product state in the full Hilbert space, $\ket{\psi_s}\otimes\ket{\phi}$. The system and the meter interact via the Hamiltonian $H_{\mathrm{tot}}=\tilde g(t)\,A\otimes\hat p$, with $g=\int_0^T\tilde g(t)\,\mathrm{d}t\ll\Delta$, which evolves the composite state as
\begin{equation}
\ket{\Phi}=e^{-igA\otimes\hat p}\,\ket{\psi_s}\otimes\ket{\phi}.
\end{equation}
Post-selecting the system state on $\ket{\psi_f}$ (with $\braket{\psi_f}{\psi_s}\neq0$) leaves the unnormalized pointer state
\begin{eqnarray}
\ket{\phi_f}&=&\bra{\psi_f}e^{-igA\otimes\hat p}\ket{\psi_s}\ket{\phi}
\simeq \braket{\psi_f}{\psi_s}\big(1-ig\Aw\hat p\big)\ket{\phi}\simeq \braket{\psi_f}{\psi_s}\,e^{-ig\Aw\hat p}\ket{\phi}\nonumber\\
&=&\braket{\psi_f}{\psi_s}\,\int\mathrm{d}q\,\phi(q-g\Aw)\lvert q\rangle,
\end{eqnarray}
with the weak value introduced as the transition matrix element of $A$ between the pre- and post-selected states, $\Aw=\bra{\psi_f}A\ket{\psi_s}/\braket{\psi_f}{\psi_s}$.
Here, the first approximation is valid for $|g\Aw|/\Delta\ll1$ and $\tfrac{|g|}{\Delta}\big|\me{\psi_f}{A^n}{\psi_s}/\me{\psi_f}{A}{\psi_s}\big|^{1/(n-1)}\ll1$ for all $n\geq2$, while in the second a reexponentiation was employed. The resulting exponential operator thus displaces the kernel of the pointer state in coordinate representation by $g\Aw$, which results in the mean and the variance of the position of the pointer,
\begin{equation}
\langle q\rangle=\frac{\me{\phi_f}{\hat q}{\phi_f}}{\braket{\phi_f}{\phi_f}}=g\,\mathrm{Re}\,\Aw,\qquad \Var(q)=\Delta^2 .
\label{SM:eq:Sqshift}
\end{equation}
Thus, the recorded signal is $g\,\mathrm{Re}\,\Aw$, with a residual variance fixed by the meter width. For small $\Delta$, the measurement uncertainty is reduced, but at the cost of a tighter domain of validity of the leading-order approximation itself.

For a mixed pre-selected state $\rs$, the same steps apply with a pure meter state, $\rs\otimes\ket{\phi}\bra{\phi}$, and with a post-selection on $\rf$, resulting in the displaced pointer state $\propto e^{-ig\Aw\hat p}\ket{\phi}\bra{\phi}e^{ig\Aw^{*}\hat p}$ with
\begin{equation}
\Aw=\Tr[\rs\rf A]/\Tr[\rs\rf]=\Tr[\tsf A],\quad \tsf=\rs\rf/\Tr[\rs\rf].
\end{equation}
Here, the transition matrix $\tsf$ has been introduced, governing the general dynamics of weak measurements.

\section{Bound on the weak-value rate for unitary evolution}
\label{SM:sm:cs}

\subsection{Pure states}
\label{SM:sm:pure}

In this section, we derive the equations of motion for the weak value for pure pre- and post-selected states under unitary evolution.
We consider a pre-selected state of the system, $\ket{\psi_s(0)}$, evolved by the time-dependent Schr\"odinger equation
\begin{equation}\label{SM:eq:time_dep_Sch}
i\partial_t \ket{\psi_s(t)} = H \ket{\psi_s(t)},\,\,\ket{\psi_s(t)} = U_t\ket{\psi_s(0)},\,\, U_t=\mathcal{T}\,e^{-i\int_0^t\mathrm{d}t'H(t')},
\end{equation}
governed by an arbitrary time-dependent Hamiltonian $H(t)$.
The corresponding weak value of an operator $A$ after post-selecting on a state $\ket{\psi_f}$ at time $t$ is given by $A_w = \brakett{\psi_f}{A}{\psi_s (t)}/\braket{\psi_f}{\psi_s(t)}$. Its rate of change follows directly from Eq.~\eqref{SM:eq:time_dep_Sch},
\begin{eqnarray}
\frac{\mathrm{d} A_w}{\mathrm{d}t}
&=& \frac{\brakett{\psi_f}{A(-i H)}{\psi_s(t)}}
{\braket{\psi_f}{\psi_s(t)}}
- \frac{\brakett{\psi_f}{A}{\psi_s(t)}
\brakett{\psi_f}{(-i H)}{\psi_s(t)}}
{\braket{\psi_f}{\psi_s(t)}^2}\nonumber\\
&=& -i[(A H)_w - A_w H_w]
\equiv -i\,\covt{w}(A,H)
= -i\,\big(\delta\!\Aw\,\delta_{\rs}H\big)_w,
\end{eqnarray}
with $\delta\!\Aw=A-\Aw\id$ and $\delta_{\rs}H=H-\langle H\rangle_{\rs}\id$, where $\langle H\rangle_{\rs}=\Tr[\rs H]$ and
$\rs=\ket{\psi_s}\bra{\psi_s}$. Note that this generalized weak-value covariance is not symmetric, $\covt{w}(A,H)\neq\covt{w}(H,A)$, but obeys the relation $\covt{w}(A,H)-\covt{w}(H,A)=([A,H])_w$.
Taking the real part and using $\mathrm{Re}(-iz)=\mathrm{Im}(z)$ gives the measured rate $\tfrac{\mathrm{d}}{\mathrm{d}t}\mathrm{Re}\,\Aw=\mathrm{Im}\,\covt{w}(A,H)$.

Using the last expression and the Cauchy--Schwarz
inequality for states,
$\lvert\braket{a}{b}\rvert\leq
\lVert\ket{a}\rVert\,\lVert\ket{b}\rVert$,
one finds
\begin{eqnarray}
\left|\frac{\mathrm{d} A_w}{\mathrm{d}t}\right|
&=&\frac{\lvert\brakett{\psi_f}{\delta\!\Aw\,
\delta_{\rs}H}{\psi_s}\rvert}
{\lvert\braket{\psi_f}{\psi_s}\rvert}
\leq\frac{\lVert\delta\!\Aw^{\dagger}\ket{\psi_f}
\rVert\,\lVert\delta_{\rs}H\ket{\psi_s}\rVert}
{\lvert\braket{\psi_f}{\psi_s}\rvert}
\nonumber\\
&=&\frac{\sqrt{\brakett{\psi_f}{\delta\!\Aw\,
\delta\!\Aw^{\dagger}}{\psi_f}}\,
\sqrt{\brakett{\psi_s}{(\delta_{\rs}H)^2}{\psi_s}}}
{\lvert\braket{\psi_f}{\psi_s}\rvert}
=\frac{\Delta^w_{\rf}A\,\Delta_{\rs}H}
{\lvert\braket{\psi_f}{\psi_s}\rvert},
\label{SM:eq:pureBound}
\end{eqnarray}
where $\Delta^w_{\rf}A=\Tr[\rf\,\delta\!\Aw\,\delta\!\Aw^{\dagger}]^{1/2}$ is the standard deviation from the weak value with
$\rf=\ket{\psi_f}\bra{\psi_f}$, while $\Delta^2_{\rs}H=\Tr[\rs\,\delta_{\rs} H\delta_{\rs} H^{\dagger}]$ is the usual operator variance.

\subsection{Mixed states}\label{SM:sm:mixed}
Next, we generalize the formalism to mixed pre- and post-selected states, $\rs$ and $\rf$, respectively. For unitary dynamics, $\dot{\rho}_s(t) = -i[H(t),\rs(t)]$, the rate of change of the weak value, $\Aw=\Tr[\rs(t)\rf A]/\Tr[\rs(t)\rf]$, can be written as
\begin{equation}
\frac{\mathrm{d} A_w}{\mathrm{d}t}
=\frac{\Tr[\dot{\rho}_s\rf A]}{\Tr[\rs\rf]}
-\frac{\Tr[\rs\rf A]}{\Tr[\rs\rf]}\frac{\Tr[\dot{\rho}_s\rf]}{\Tr[\rs\rf]}=
i\!\left(\frac{\Tr[[\rs,H]\rf A]}{\Tr[\rs\rf]}
-\Aw\frac{\Tr[[\rs,H]\rf]}{\Tr[\rs\rf]}\right)
=
i\,\frac{\Tr[[\rs,\delta_{\rs}H]\,\rf\,
\delta\!\Aw]}{\Tr[\rs\rf]},
\label{SM:eq:dqdt}
\end{equation}
where the last form provides the weak-value Ehrenfest identity. Note that for $\rf\propto\id$, with $\Aw=\langle A\rangle_{\rs}$ and $\mathrm{d}\Aw/\mathrm{d}t=\langle\dot A\rangle_{\rs}$, one recovers the usual Ehrenfest identity, $\langle\dot A\rangle_{\rs}=-i\langle[\delta_{\rs}A,\delta_{\rs}H]\rangle_{\rs}$.

Note that for pure states,
$\rs=\ket{\psi_s}\bra{\psi_s}$ and
$\rf=\ket{\psi_f}\bra{\psi_f}$, due to the fact
that the transition matrix element of
$\delta\!\Aw$ vanishes,
$\brakett{\psi_f}{\delta\!\Aw}{\psi_s}=0$,
Eq.~\eqref{SM:eq:dqdt} reduces to the pure-state
weak-value expression of Sec.~\ref{SM:sm:pure},
\begin{eqnarray}
\frac{\mathrm{d} A_w}{\mathrm{d}t}
&=&-i\,\frac{\braket{\psi_s}{\psi_f}
\brakett{\psi_f}{\delta\!\Aw\,\delta_{\rs}H}{\psi_s}
-\brakett{\psi_s}{\delta_{\rs}H}{\psi_f}
\brakett{\psi_f}{\delta\!\Aw}{\psi_s}}
{\lvert\braket{\psi_f}{\psi_s}\rvert^2}
\nonumber\\
&=&-i\,\frac{\brakett{\psi_f}{\delta\!\Aw\,
\delta_{\rs}H}{\psi_s}}{\braket{\psi_f}{\psi_s}}
=-i\,\big(\delta\!\Aw\,\delta_{\rs}H\big)_w.
\end{eqnarray}

To bound the rate of Eq.~\eqref{SM:eq:dqdt}, we use the
Cauchy--Schwarz inequality,
$\lvert\Tr[X^\dagger Y]\rvert\leq
\sqrt{\Tr[X^\dagger X]\Tr[Y^\dagger Y]}$, with
$X=\sqrt{\rf}\,[\rs,\delta_{\rs}H]^{\dagger}$ and
$Y=\sqrt{\rf}\,\delta\!\Aw$ yielding
\begin{eqnarray}
\left|\frac{\mathrm{d} A_w}{\mathrm{d}t}\right|
=\frac{\lvert\Tr[[\rs,\delta_{\rs}H]\,\rf\,
\delta\!\Aw]\rvert}{\Tr[\rs\rf]}
\leq\frac{\Tr[\rf\,\lvert[\rs,\delta_{\rs}H]\rvert^2]^{1/2}}
{\Tr[\rs\rf]}\,\Dpost
\leq\frac{\Delta_{\rs}H}{\Tr[\rs\rf]}\,\Dpost,
\label{SM:eq:CSbound}
\end{eqnarray}
where $\lvert O\rvert^2=O^{\dagger}O$, and in the last step,
the positive operator $\lvert[\rs,\delta_{\rs}H]\rvert^2$
was bounded by its maximum eigenvalue,
$\Tr[\rf\,\lvert[\rs,\delta_{\rs}H]\rvert^2]\leq
\opnorm{[\rs,\delta_{\rs}H]}^2$. As $i[\rs,\delta_{\rs}H]$
is Hermitian and traceless, its eigenvalues
$\lambda_k$ are real and add up to zero, while those of
$\lvert[\rs,\delta_{\rs}H]\rvert^2$ are $\lambda_k^2$.
The eigenvalue with the largest absolute value,
$\lambda_m$, thus satisfies
$2|\lambda_m|=|\lambda_m|
+\lvert\sum_{k\neq m}\lambda_k\rvert
\leq\sum_k|\lambda_k|$, by which
\begin{equation}
\opnorm{[\rs,\delta_{\rs}H]}
=|\lambda_m|
\leq\tfrac12\sum_k|\lambda_k|
=\tfrac12\lVert[\rs,\delta_{\rs}H]\rVert_1
\leq\lVert\delta_{\rs}H\sqrt{\rs}\rVert_2\,
\lVert\sqrt{\rs}\rVert_2=\Delta_{\rs}H,
\label{SM:eq:normsteps}
\end{equation}
with the trace norm
$\lVert O\rVert_1=\Tr[(O^{\dagger}O)^{1/2}]$ and the
Hilbert--Schmidt norm
$\lVert O\rVert_2=\Tr[O^{\dagger}O]^{1/2}$. 
The second inequality follows from the triangle inequality for the
two terms of the commutator, which have the same trace
norm as Hermitian conjugates of each other, and from
$\lVert XY\rVert_1\leq\lVert X\rVert_2\lVert Y\rVert_2$
with $X=\delta_{\rs}H\sqrt{\rs}$ and $Y=\sqrt{\rs}$.
The dispersion $\Dpost$ is finite for any $\Aw$ and the
only singularity can stem from the overlap $\Tr[\rs\rf]$
in the prefactor. As
$\Dpost^2=(\Delta_{\rf}A)^2
+\lvert\Aw-\langle A\rangle_{\rf}\rvert^2$ with the
ordinary variance
$(\Delta_{\rf}A)^2=\Tr[\rf A^2]-\langle A\rangle_{\rf}^2$
and $\langle A\rangle_{\rf}=\Tr[\rf A]$, the pre-selected
state appears only through this overlap, the energy
dispersion and the distance of the weak value from the
post-selected mean. The energy scale is $\Delta_{\rs}H$ centered at $\langle H\rangle_{\rs}$, as any constant can be subtracted from $H$ in the commutator and this center gives the smallest dispersion. The bound vanishes for $\rf A=a\rf$, where $\rf\,\delta\!\Aw=0$ and the weak value stays constant, $\Aw=a$.
Inverting Eq.~\eqref{SM:eq:CSbound} as in the Mandelstam--Tamm construction gives the minimal time over which the weak value can change by a prescribed amount $|\delta\Aw|$,
\begin{equation}
\tau^{w}_{\mathrm{QSL}}
=
\frac{\Tr[\rs\rf]\,|\delta\Aw|}{\Delta_{\rs}H\,\Dpost}.
\label{SM:eq:tauQSLcs}
\end{equation}

Let us finally note that the dispersion of $H$ could have been chosen as the deviation from its corresponding weak value for better illustration. However, that would have resulted in a looser bound as
\begin{equation}
(\Delta^w_{\rs}H)^2
=
(\Delta_{\rs}H)^2+\big(\langle H\rangle_{\rs}-\mathrm{Re}\,H_w\big)^2+(\mathrm{Im}\,H_w)^2
\;\geq\;
(\Delta_{\rs}H)^2.
\end{equation}
Equality only holds if $H_w$ is real and equal to $\langle H\rangle_{\rs}$, as for $\rf\propto\id$.

\subsection{Tightness of the bound}
\label{SM:sm:CSsat}
The bound in Eq.~\eqref{SM:eq:CSbound} follows from two
steps. These are the Cauchy--Schwarz inequality, which
gives the first inequality in Eq.~\eqref{SM:eq:CSbound},
and the norm inequalities of
Eq.~\eqref{SM:eq:normsteps}. The first inequality
becomes an equality if and only if
\begin{equation}
\rf\,\delta\!\Aw=c\,\rf\,[\delta_{\rs}H,\rs]
\label{SM:eq:CSsatmixed}
\end{equation}
with a constant $c$, which aligns the weak-value
deviation with the commutator in the post-selected
state. Note that no commutation between $\rs$ and $\rf$
is required. The norm inequalities become equalities
for pure $\rs=\ket{\psi_s}\bra{\psi_s}$ and $\rf$
supported in the subspace spanned by $\ket{\psi_s}$ and
$\delta_{\rs}H\ket{\psi_s}$, while they are in general
not tight for mixed $\rs$. For pure pre- and
post-selection, the bound of Eq.~\eqref{SM:eq:pureBound} is
tighter than Eq.~\eqref{SM:eq:CSbound} by the factor
$\lvert\braket{\psi_f}{\psi_s}\rvert$ and is saturated
for
\begin{equation}
\delta_{\rs}H\ket{\psi_s}\propto
\delta\!\Aw^{\dagger}\ket{\psi_f}.
\label{SM:eq:CSsat}
\end{equation}

\section{Purity dynamics}
\label{SM:sm:purity}
The transition-matrix purity, $P_{sf}=\Tr[\tsf\tsf^{\dagger}]=\Tr[\rs^2\rf^2]/\Tr[\rs\rf]^2$, determines the second R\'enyi pseudo-entropy of $\tsf$.
For unitary dynamics, $\dot{\rho}_s=-i[H,\rs]$, its derivative is
\begin{equation}
\partial_t P_{sf}
=
-i\,\frac{\Tr[\rs^2[\rf^2,H]]}{\Tr[\rs\rf]^2}
+
2iP_{sf}\,\frac{\Tr[\rs[\rf,H]]}{\Tr[\rs\rf]}
=
-\Tr[HM],
\qquad
M
=
\frac{i[\rs^2,\rf^2]}{\Tr[\rs\rf]^2}
-
\frac{2iP_{sf}[\rs,\rf]}{\Tr[\rs\rf]},
\label{SM:eq:Pdot}
\end{equation}
with $M$ Hermitian, so $P_{sf}$ is preserved whenever $H$ is orthogonal to $M$ in the Hilbert--Schmidt inner product, $\Tr[HM]=0$. We note that for $[H,\rf]=0$, both traces in
Eq.~\eqref{SM:eq:Pdot} vanish at all times and $P_{sf}$
is preserved, similar to the purity of the system
under unitary evolution, $\Tr[\rs^2]$, which is
recovered for $\rf\propto\id$.

For $[\rs,\rf]=0$, on the other hand, one has $M=0$
at that instant and $\partial_tP_{sf}=0$ for any
$H$, while $P_{sf}$ departs from this value
quadratically in time.

\subsection{Purity speed limit}
\label{SM:sm:Pbound}
Denoting the Hermitian composite 
\begin{equation}
B_{sf}=\{\rs,\rf^2\}
\end{equation}
in the first term in Eq.~\eqref{SM:eq:Pdot} and rewriting the time derivative in a more convenient form as
\begin{equation}
\partial_t P_{sf}
=
-i\,\frac{\Tr[\rs[\{\rs,\rf^2\},H]]}{\Tr[\rs\rf]^2}
+
2iP_{sf}\,\frac{\Tr[\rs[\rf,H]]}{\Tr[\rs\rf]},
\end{equation}
one can directly apply the Robertson inequality, $\lvert\Tr[\rs[B_{sf},H]]\rvert\leq2\Delta_{\rs}B_{sf}\,\Delta_{\rs}H$, to both terms,
\begin{eqnarray}
\left|\partial_t P_{sf}\right|
&\leq&
\frac{2\,\Delta_{\rs}H}{\Tr[\rs\rf]}
\left[\frac{\Delta_{\rs}B_{sf}}{\Tr[\rs\rf]}
+2P_{sf}\,\Delta_{\rs}\rf\right]
\leq
\frac{4\,\opnorm{\rf}\,\Delta_{\rs}H}{\Tr[\rs\rf]}
\sqrt{P_{sf}}\,\bigl(\opnorm{\rs}^{1/2}
+\sqrt{P_{sf}}\bigr)
\nonumber\\
&\leq&
\frac{4\,\Delta_{\rs}H}{\Tr[\rs\rf]}
\sqrt{P_{sf}}\,\bigl(1+\sqrt{P_{sf}}\bigr).
\label{SM:eq:Pbound}
\end{eqnarray}
Here, the second form uses the upper bound on
the positive operator $B_{sf}^2$,
$(\Delta_{\rs}B_{sf})^2\leq\Tr[\rs B_{sf}^2]
=3\Tr[\rs\,\rf^2\rs^2\rf^2]+\Tr[\rs^3\rf^4]
\leq4\opnorm{\rs}\Tr[\rs^2\rf^4]\leq
4\opnorm{\rs}\opnorm{\rf}^2\Tr[\rs^2\rf^2]$,
where $\opnorm{\rs}$ and $\opnorm{\rf}^2$ were
pulled out of the traces due to the positivity
of $\rf^2\rs^2\rf^2$ and $\rs\rf^2\rs$. Together
with $\Delta_{\rs}\rf\leq\opnorm{\rf}$ and
$\sqrt{\Tr[\rs^2\rf^2]}/\Tr[\rs\rf]=\sqrt{P_{sf}}$,
this gives the second
form, and with
$\opnorm{\rs},\opnorm{\rf}\leq1$ the last one.
Note that the bound remains finite for $[H,\rf]=0$
and $[\rs,\rf]=0$, where the exact rate vanishes.

Inverting Eq.~\eqref{SM:eq:Pbound} gives the minimal time over which the purity can depart from its initial value by $|\delta P_{sf}|$,
\begin{equation}
T_{sf}
=
\frac{\Tr[\rs\rf]\,|\delta P_{sf}|}{4\,\Delta_{\rs}H\,\sqrt{P_{sf}}\bigl(1+\sqrt{P_{sf}}\bigr)}.
\label{SM:eq:Tsfbound}
\end{equation}
This final form of the bound, however, cannot be saturated for
$\Delta_{\rs}H>0$, as the variances were replaced
by the second moments,
$(\Delta_{\rs}B_{sf})^2=\Tr[\rs B_{sf}^2]
-\langle B_{sf}\rangle_{\rs}^2$ and
$(\Delta_{\rs}\rf)^2=\Tr[\rs\rf^2]
-\langle\rf\rangle_{\rs}^2$. The neglected terms,
$\langle B_{sf}\rangle_{\rs}^2
=4\Tr[\rs^2\rf^2]^2$ and
$\langle\rf\rangle_{\rs}^2=\Tr[\rs\rf]^2$, are
both strictly positive for a finite overlap.
Thus, the second inequality in
Eq.~\eqref{SM:eq:Pbound} is always strict, and the
first form in terms of $\Delta_{\rs}B_{sf}$ and
$\Delta_{\rs}\rf$ provides the tighter bound.

\section{SLD speed limit on the weak value}
\label{SM:sm:sld}
\subsection{Weak value bound via the Fisher information}
\label{SM:sm:SLDderiv}
In this section, we provide the essential details for the most general time evolution governed by the symmetric logarithmic derivative (SLD) $L$, which describes the time evolution of the density matrix by $\dot\rho_s=\tfrac12\{L,\rs\}$. Inserting this into the time derivative of the weak value, one finds
\begin{equation}
\frac{\mathrm{d}\Aw}{\mathrm{d}t}
=
\frac{\Tr[\dot{\rho}_s\,\rf A]}{\Tr[\rs\rf]}
-
\Aw\,\frac{\Tr[\dot{\rho}_s\,\rf]}{\Tr[\rs\rf]}
=
\frac{\Tr[\dot{\rho}_s\,\rf\,\delta\!\Aw]}{\Tr[\rs\rf]}
=
\frac{\Tr[\{L,\rs\}\,\rf\,\delta\!\Aw]}{2\Tr[\rs\rf]},
\qquad
\delta\!\Aw=A-\Aw\id,
\label{SM:eq:SLDexact}
\end{equation}
where in the last step $\dot\rho_s=\tfrac12\{L,\rs\}$
was substituted. Note that the unitary case is
restored by the SLD satisfying
$\tfrac12\{L,\rs\}=-i[H,\rs]$, which in the
eigenbasis of $\rs=\sum_j p_j\ket{j}\bra{j}$ reads
$L_{jk}=-2i\,\frac{p_k-p_j}{p_j+p_k}H_{jk},\,H_{jk}=\langle j\lvert H\rvert k\rangle$, and
by which Eq.~\eqref{SM:eq:SLDexact} gives back
Eq.~\eqref{SM:eq:dqdt}.

Similarly to the unitary case, the Cauchy--Schwarz
inequality with $X=\sqrt{\rf}\,\{L,\rs\}$ and
$Y=\sqrt{\rf}\,\delta\!\Aw$ gives
\begin{eqnarray}
\left|\frac{\mathrm{d} A_w}{\mathrm{d}t}\right|
\leq\frac{\Tr[\rf\,\{L,\rs\}^2]^{1/2}}
{2\Tr[\rs\rf]}\,\Dpost\leq\frac{\sqrt{\Fisher_{\rs}}}
{2\Tr[\rs\rf]}\,\Dpost,
\label{SM:eq:SLDbound}
\end{eqnarray}
with the quantum Fisher information
$\Fisher_{\rs}=\Tr[\rs L^2]$. As $\{L,\rs\}$ is
Hermitian and traceless by $\Tr[\rs L]=0$ it
obeys the same norm inequalities as the commutator in
Eq.~\eqref{SM:eq:normsteps},
$\opnorm{\{L,\rs\}}\leq\tfrac12\lVert\{L,\rs\}\rVert_1
\leq\lVert L\sqrt{\rs}\rVert_2\,\lVert\sqrt{\rs}\rVert_2
=\sqrt{\Fisher_{\rs}}$. Note that the bound
differs from the unitary one only by the
replacement $\Delta_{\rs}H\to\sqrt{\Fisher_{\rs}}/2$
and holds for arbitrary dynamics of $\rs$.

Inverting Eq.~\eqref{SM:eq:SLDbound} gives the
minimal time over which the weak value can change
by $|\delta\Aw|$,
\begin{equation}
\tau^{w}_{\mathrm{QSL}}
=
\frac{2\Tr[\rs\rf]\,|\delta\Aw|}
{\sqrt{\Fisher_{\rs}}\,\Dpost},
\label{SM:eq:tauQSLsld}
\end{equation}
where the time--information rate
$\sqrt{\Fisher_{\rs}}$ of
Refs.~\cite{Nicholson2020,GarciaPintos2022}
replaces the energy dispersion of
Eq.~\eqref{SM:eq:tauQSLcs}. Note that for unitary
evolution, with
$L_{ij}=-2i\,\frac{p_j-p_i}{p_i+p_j}H_{ij}$ in the
eigenbasis of $\rs=\sum_i p_i\ket{i}\bra{i}$, one
finds \cite{Uhlmann1992,BraunsteinCaves1994,Taddei2013,Toth2014}
\begin{eqnarray}
\frac{\Fisher_{\rs}}{4}
&=&\sum_{i\neq j}p_i\!\left(\frac{p_j-p_i}{p_i+p_j}
\right)^{\!2}\!|H_{ij}|^2
\leq\sum_{i\neq j}p_i|H_{ij}|^2
\nonumber\\
&\leq&\sum_{i\neq j}p_i|H_{ij}|^2
+\sum_i p_iH_{ii}^2
-\Big(\sum_i p_iH_{ii}\Big)^2
\nonumber\\
&=&\sum_{i,j}p_i|H_{ij}|^2-\langle H\rangle_{\rs}^2
=\langle H^2\rangle_{\rs}-\langle H\rangle_{\rs}^2
=(\Delta_{\rs}H)^2,
\label{SM:eq:SLDcontrast}
\end{eqnarray}
where the first inequality uses
$(p_j-p_i)^2\leq(p_i+p_j)^2$ and the second one
the positivity of the variance of the diagonal
elements $H_{ii}$ with the weights $p_i$. Both
become equalities for pure $\rs$. The tightness of the bound follows the same way
as in Sec.~\ref{SM:sm:CSsat}. The first inequality in
Eq.~\eqref{SM:eq:SLDbound} becomes an equality if and only
if
$\rf\,\delta\!\Aw=c\,\rf\,\{L,\rs\}$ with a constant $c$.
For pure pre- and post-selection,
Eq.~\eqref{SM:eq:SLDexact} reduces to
$\mathrm{d}\Aw/\mathrm{d}t
=\brakett{\psi_f}{\delta\!\Aw L}{\psi_s}/
(2\braket{\psi_f}{\psi_s})$, and the tighter bound
$\sqrt{\Fisher_{\rs}}\,\Dpost/
(2\lvert\braket{\psi_f}{\psi_s}\rvert)$ is saturated for
$L\ket{\psi_s}\propto\delta\!\Aw^{\dagger}
\ket{\psi_f}$, which for unitary evolution,
$L\ket{\psi_s}=-2i\,\delta_{\rs}H\ket{\psi_s}$,
gives back Eq.~\eqref{SM:eq:CSsat}. The last step
leading to Eq.~\eqref{SM:eq:SLDbound} becomes an equality,
e.g., for the coherent part of the driven qubit of
Sec.~\ref{SM:sm:qubitWV} at the minima of the overlap.

\section{Coherent and incoherent refinement}
\label{SM:sm:SLDcohinc}

The SLD bound admits a refinement that resolves the motion of the pre-selected state into incoherent and coherent parts, governing the evolution of the diagonal and off-diagonal density matrix elements, respectively. In the instantaneous eigenbasis, $\rs=\sum_jp_j\ket{j}\bra{j}$, this appears as diagonal and off-diagonal contributions to the SLD \cite{GarciaPintos2022},
\begin{equation}
L=L_C+L_I,
\qquad
L_I=\sum_{p_j>0}\frac{\dot p_j}{p_j}\ket{j}\bra{j},
\qquad
L_C=\sum_{j\neq k}\frac{2\bra{j}\dot{\rho}_s\ket{k}}{p_j+p_k}\ket{j}\bra{k},
\label{SM:eq:LCLI}
\end{equation}
where $L_I$ is the incoherent part changing only the eigenvalues and the entropy of $\rs$. Conversely, $L_C$ is the coherent part modifying only the eigenvectors and preserving the entropy of $\rs$. For unitary evolution generated by the Hamiltonian $H$, one has $L_C=-2i\sum_{j\neq k}(p_k-p_j)/(p_j+p_k)\,H_{jk}\ket{j}\bra{k}$ and $L_I=0$. The two parts are orthogonal to each other under $\rs$ and to $\rs$ itself, $\Tr[\rs L_C]=\Tr[\rs L_I]=\Tr[\rs L_CL_I]=0$, as $\rs$ and $L_I$ are codiagonal while $L_C$ has no diagonal elements. The Fisher information therefore decomposes additively \cite{GarciaPintos2022},
\begin{equation}
\Fisher_{\rs}=\Fisher_C+\Fisher_I,
\qquad
\Fisher_C=2\!\sum_{j\neq k}\frac{|\bra{j}\dot{\rho}_s\ket{k}|^2}{p_j+p_k},
\qquad
\Fisher_I=\!\sum_{p_j>0}\frac{\dot p_j^{\,2}}{p_j},
\label{SM:eq:FCFIsplit}
\end{equation}
where $\Fisher_C$ plays the role of the energy
fluctuations, with $\Fisher_C=4(\Delta_{\rs}H)^2$ for
pure $\rs$ under unitary dynamics, and $\Fisher_I$ is the
classical Fisher information of the eigenvalues $p_j$
governing the time--information uncertainty relation.
The linearity of Eq.~\eqref{SM:eq:SLDexact} in the SLD
allows for the same additive split of the
weak-value rate,
\begin{equation}
\dot A_{w,X}
=
\frac{\Tr[\{L_X,\rs\}\,\rf\,\delta\!\Aw]}{2\Tr[\rs\rf]},
\qquad X=C,I.
\label{SM:eq:SLDcohincSplit}
\end{equation}
As $\Tr[\rs L_X]=0$, the operators $\{L_X,\rs\}$
are Hermitian and traceless as well, and the steps
leading to Eq.~\eqref{SM:eq:SLDbound} apply to each part,
\begin{equation}
|\dot A_{w,X}|
\leq\frac{\Tr[\rf\,\{L_X,\rs\}^2]^{1/2}}
{2\Tr[\rs\rf]}\,\Dpost
\leq\frac{\sqrt{\Fisher_X}}{2\Tr[\rs\rf]}\,\Dpost,
\qquad X=C,I,
\label{SM:eq:SLDcohincPart}
\end{equation}
which gives for the full rate
\begin{equation}
\left|\frac{\mathrm{d}\Aw}{\mathrm{d}t}\right|
\leq\frac{\sqrt{\Fisher_C}+\sqrt{\Fisher_I}}
{2\Tr[\rs\rf]}\,\Dpost.
\label{SM:eq:SLDcohincBound}
\end{equation}

The bounds of Eq.~\eqref{SM:eq:SLDcohincPart} contain the
full dispersion $\Dpost$ in both parts, and their sum
in Eq.~\eqref{SM:eq:SLDcohincBound} is looser than
Eq.~\eqref{SM:eq:SLDbound}, as
$\sqrt{\Fisher_C}+\sqrt{\Fisher_I}\geq
\sqrt{\Fisher_C+\Fisher_I}$. A tightening by
additive sector bounds requires that the observable
itself split in the $\rs$-eigenbasis. Writing $A=\sum_{j,k}A_{jk}\ket{j}\bra{k}$ \cite{GarciaPintos2022},
\begin{equation}
A=A_C+A_I,
\qquad
A_I=\sum_j A_{jj}\ket{j}\bra{j},
\qquad
A_C=\sum_{j\neq k}A_{jk}\ket{j}\bra{k},
\label{SM:eq:ACAI}
\end{equation}
defines the incoherent ($A_I$, diagonal) and coherent ($A_C$, off-diagonal) parts in the same way as $L_I,L_C$ in Eq.~\eqref{SM:eq:LCLI}, but with the matrix elements $A_{jk}=\bra{j}A\ket{k}$. When $[\rs,\rf]=0$, $\rf=\sum_jq_j\ket{j}\bra{j}$ is codiagonal with $\rs$, so $\Aw=\sum_jp_jq_jA_{jj}/\Tr[\rs\rf]$ is real and depends only on $A_I$, and the deviation from the weak value becomes $\delta\!\Aw=\delta\!A_{w,C}+\delta\!A_{w,I}$ with the off-diagonal $\delta\!A_{w,C}=A_C$ and the diagonal $\delta\!A_{w,I}=A_{I}-\Aw\id$.
Within this assumption, we exploit that the traces $\Tr[\{L_C,\rs\}\,\rf\,\delta\!A_{w,I}]$ and $\Tr[\{L_I,\rs\}\,\rf\,\delta\!A_{w,C}]$ vanish, the former because $\{L_C,\rs\}$ is off-diagonal while $\rf\,\delta\!A_{w,I}$ is diagonal. Each part is paired only with the corresponding part of the observable,
\begin{equation}
\dot A_{w,C}
=
\frac{\Tr[\{L_C,\rs\}\,\rf\,\delta\!A_{w,C}]}{2\Tr[\rs\rf]},
\qquad
\dot A_{w,I}
=
\frac{\Tr[\{L_I,\rs\}\,\rf\,\delta\!A_{w,I}]}{2\Tr[\rs\rf]}.
\label{SM:eq:SLDcohincDecoupled}
\end{equation}
Correspondingly, the steps leading to
Eq.~\eqref{SM:eq:SLDcohincPart} apply to these reduced terms
separately, which gives for the full weak-value rate
\begin{equation}
\left|\frac{\mathrm{d}\Aw}{\mathrm{d}t}\right|
\leq\frac{1}{2\Tr[\rs\rf]}
\Big[\sqrt{\Fisher_C}\,\Delta^w_{\rf}A_C
+\sqrt{\Fisher_I}\,\Delta^w_{\rf}A_I\Big],
\label{SM:eq:SLDadditive}
\end{equation}
with
$\Delta^w_{\rf}A_X=\Tr[\rf\,(\delta\!A_{w,X})^2]^{1/2}$. As $\Dpost^2=(\Delta^w_{\rf}A_C)^2
+(\Delta^w_{\rf}A_I)^2$ for diagonal $\rf$, the
Cauchy--Schwarz inequality shows that
Eq.~\eqref{SM:eq:SLDadditive} is tighter than
Eq.~\eqref{SM:eq:SLDbound}.
Away from $[\rs,\rf]=0$, the
parts of $A$ no longer decouple, as the post-selection
mixes them.

To obtain the speed limit, we invert Eq.~\eqref{SM:eq:SLDcohincPart}, which gives the minimal times of the coherent and incoherent parts,
\begin{equation}
\tau^{w,X}_{\mathrm{QSL}}
=
\frac{2\Tr[\rs\rf]\,|\delta\Aw|}
{\sqrt{\Fisher_X}\,\Dpost},
\qquad X=C,I,
\label{SM:eq:tauQSLperch}
\end{equation}
and, as the two bounds add up in
Eq.~\eqref{SM:eq:SLDcohincBound}, the corresponding minimal
time is given by
\begin{equation}
\left(\frac{1}{\tau^{w,C}_{\mathrm{QSL}}}
+\frac{1}{\tau^{w,I}_{\mathrm{QSL}}}\right)^{\!-1}
\leq\tau^{w}_{\mathrm{QSL}}
=\left[\big(\tau^{w,C}_{\mathrm{QSL}}\big)^{-2}
+\big(\tau^{w,I}_{\mathrm{QSL}}\big)^{-2}\right]^{-1/2},
\label{SM:eq:tauQSLcompound}
\end{equation}
where $\tau^{w}_{\mathrm{QSL}}$ is the minimal time of
Eq.~\eqref{SM:eq:tauQSLsld} and the equality follows from
$\Fisher_{\rs}=\Fisher_C+\Fisher_I$. Both sides are governed by the shorter of the two. For
purely incoherent dynamics, $\Fisher_C\to0$, and for
unitary dynamics, $\Fisher_I\to0$,
Eq.~\eqref{SM:eq:tauQSLcompound} reduces to the remaining
$\tau^{w,X}_{\mathrm{QSL}}$.

\section{Purity dynamics and speed limit with SLD}
\label{SM:sm:SLDP}

\subsection{Purity speed limit via the Fisher information}
\label{SM:sm:SLDPbound}
Next, we extend the purity bound to arbitrary
dynamics. Inserting $\dot\rho_s=\tfrac12\{L,\rs\}$
into the time derivative of $P_{sf}$ one finds
\begin{eqnarray}
\dot P_{sf}
=\frac{\Tr[\{\rs,\{L,\rs\}\}\rf^2]}
{2\Tr[\rs\rf]^2}
-P_{sf}\,\frac{\Tr[\{L,\rs\}\rf]}{\Tr[\rs\rf]}
=\frac{\Tr[\rs\{B_{sf},L\}]}{2\Tr[\rs\rf]^2}
-P_{sf}\,\frac{\Tr[\rs\{\rf,L\}]}{\Tr[\rs\rf]}.
\label{SM:eq:SLDPdot}
\end{eqnarray}
As $B_{sf}$ and $\rf$ are Hermitian and
$\Tr[\rs L]=0$, the Cauchy--Schwarz inequality
gives
$\lvert\Tr[\rs\{B_{sf},L\}]\rvert\leq
2\sqrt{\Fisher_{\rs}}\,\Delta_{\rs}B_{sf}$
and
$\lvert\Tr[\rs\{\rf,L\}]\rvert\leq
2\sqrt{\Fisher_{\rs}}\,\Delta_{\rs}\rf$, and so
\begin{eqnarray}
|\dot P_{sf}|
&\leq&
\frac{\sqrt{\Fisher_{\rs}}}{\Tr[\rs\rf]}
\left[\frac{\Delta_{\rs}B_{sf}}{\Tr[\rs\rf]}
+2P_{sf}\,\Delta_{\rs}\rf\right]
\label{SM:eq:SLDPtwoCS}\\
&\leq&
\frac{2\opnorm{\rf}\,\sqrt{\Fisher_{\rs}}}
{\Tr[\rs\rf]}\sqrt{P_{sf}}\bigl(1+\sqrt{P_{sf}}\bigr)\leq\frac{2\,\sqrt{\Fisher_{\rs}}}
{\Tr[\rs\rf]}\sqrt{P_{sf}}\bigl(1+\sqrt{P_{sf}}\bigr).
\label{SM:eq:SLDPbound}
\end{eqnarray}
Similarly to the unitary case in
Eq.~\eqref{SM:eq:Pbound}, the second form follows
from the same upper bounds on
$\Delta_{\rs}B_{sf}$ and $\Delta_{\rs}\rf$, and
so it does not become tight either, as the
variances are again replaced by the second
moments.
Compared to Eq.~\eqref{SM:eq:Pbound}, only
$\Delta_{\rs}H$ is replaced by
$\sqrt{\Fisher_{\rs}}/2$, and thus, for unitary evolution, it is always tighter by Eq.~\eqref{SM:eq:SLDcontrast}, with equality holding for pure $\rs$.
Inverting Eq.~\eqref{SM:eq:SLDPbound} gives the
minimal time for a change $|\delta P_{sf}|$ in
the purity,
\begin{equation}
T_{sf}
=
\frac{\Tr[\rs\rf]\,|\delta P_{sf}|}
{2\opnorm{\rf}\sqrt{\Fisher_{\rs}}
\sqrt{P_{sf}}(1+\sqrt{P_{sf}})},
\label{SM:eq:TsfSLD}
\end{equation}
which for $P_{sf}=1$ reduces to
$T_{sf}=\Tr[\rs\rf]\,|\delta P_{sf}|/
(4\opnorm{\rf}\sqrt{\Fisher_{\rs}})$.

The first form in Eq.~\eqref{SM:eq:SLDPtwoCS} can
only become an equality if
$L\sqrt{\rs}\propto\delta_{\rs}B_{sf}\sqrt{\rs}$ and
$L\sqrt{\rs}\propto\delta_{\rs}\rf\sqrt{\rs}$ with
real proportionality factors of opposite sign, where
$\delta_{\rs}B_{sf}=B_{sf}-\langle B_{sf}
\rangle_{\rs}\id$ and
$\delta_{\rs}\rf=\rf-\Tr[\rs\rf]\id$, and if at least one of the density matrices is mixed. For pure $\rs$ and $\rf$,
$P_{sf}=1/\Tr[\rs\rf]$, and the two terms in
Eq.~\eqref{SM:eq:SLDPdot} are
$\partial_t\Tr[\rs\rf]/\Tr[\rs\rf]^2$ and
$-2\,\partial_t\Tr[\rs\rf]/\Tr[\rs\rf]^2$. As they
have opposite signs, adding their absolute values
gives three times the exact rate, and so the
bound is at least three times larger than
$|\dot P_{sf}|$.

\subsection{Coherent and incoherent split of the purity}
\label{SM:sm:SLDPcohinc}
As Eq.~\eqref{SM:eq:SLDPdot} is linear in the SLD, inserting
$L=L_C+L_I$ of Eq.~\eqref{SM:eq:LCLI} gives
$\dot P_{sf}=\dot P_{sf,C}+\dot P_{sf,I}$ with
\begin{equation}
\dot P_{sf,X}
=\frac{\Tr[\rs\{B_{sf},L_X\}]}{2\Tr[\rs\rf]^2}
-P_{sf}\,\frac{\Tr[\rs\{\rf,L_X\}]}{\Tr[\rs\rf]},
\qquad X=C,I.
\label{SM:eq:SLDPcohincSplit}
\end{equation}
Using that $\Tr[\rs L_C]=\Tr[\rs L_I]=0$, the same
Cauchy--Schwarz estimates apply to each part with
$\Fisher_{\rs}$ replaced by $\Fisher_X$ of
Eq.~\eqref{SM:eq:FCFIsplit}, which yields for arbitrary
$\rs$ and $\rf$
\begin{equation}
|\dot P_{sf,X}|
\leq
\frac{\sqrt{\Fisher_X}}{\Tr[\rs\rf]}
\left[\frac{\Delta_{\rs}B_{sf}}{\Tr[\rs\rf]}
+2P_{sf}\,\Delta_{\rs}\rf\right]
\leq
\frac{2\,\sqrt{\Fisher_X}}{\Tr[\rs\rf]}
\sqrt{P_{sf}}\bigl(1+\sqrt{P_{sf}}\bigr),
\label{SM:eq:SLDPcohinc}
\end{equation}
where the second form follows as in
Eq.~\eqref{SM:eq:SLDPbound}.

For $[\rs,\rf]=0$, both $\rf=\sum_jq_j\ket{j}\bra{j}$ and
$B_{sf}=\{\rs,\rf^2\}=2\sum_jp_jq_j^2\ket{j}\bra{j}$ are
diagonal in the eigenbasis of $\rs$. By the cyclic
property of the trace, one has
$\Tr[\rs\{B_{sf},L_X\}]=\Tr[\{\rs,L_X\}B_{sf}]$ and
$\Tr[\rs\{\rf,L_X\}]=\Tr[\{\rs,L_X\}\rf]$, where
Eq.~\eqref{SM:eq:LCLI} gives
$\{\rs,L_C\}=2\sum_{j\neq k}\bra{j}\dot{\rho}_s\ket{k}
\ket{j}\bra{k}$ and
$\{\rs,L_I\}=2\sum_j\dot p_j\ket{j}\bra{j}$. As
$\{\rs,L_C\}$ has no diagonal elements, both traces vanish
for the coherent part, and one finds
\begin{equation}
\dot P_{sf,C}=0,\qquad
\dot P_{sf}=\dot P_{sf,I}
=\frac{2}{\Tr[\rs\rf]}\sum_j\dot p_j\,q_j
\left(\frac{p_jq_j}{\Tr[\rs\rf]}-P_{sf}\right).
\label{SM:eq:SLDPcommuting}
\end{equation}
The purity then changes only through the eigenvalues of
$\rs$. For unitary dynamics, where $L=L_C$, this gives
back the vanishing rate of Eq.~\eqref{SM:eq:Pdot} for any
$H$.

\section{Weak value in the driven dissipative qubit}
\label{SM:sm:qubitWV}

\subsection{Weak value rate and its bounds}
\label{SM:sm:qubitWVgen}
In this section, we provide the details for the driven dissipative qubit, governed by Eq.~(14) of the main text. Writing $\rs=\tfrac12(\id+w\sin\theta\,\sigma_x+w\cos\theta\,\sigma_z)$ with $w(0)=1-2p_0$ and $\theta(0)=0$, the commutators $[\sigma_y,\sigma_x]=-2i\sigma_z$ and $[\sigma_y,\sigma_z]=2i\sigma_x$, together with $[\sigma_y,[\sigma_y,\sigma_{x}]]=4\sigma_{x}$, $[\sigma_y,[\sigma_y,\sigma_{z}]]=4\sigma_{z}$, $[\sigma_z,[\sigma_z,\sigma_x]]=4\sigma_x$ and $[\sigma_z,[\sigma_z,\sigma_z]]=0$, turn this master equation into
\begin{equation}
\frac{\mathrm{d}}{\mathrm{d}t}\begin{pmatrix}w\sin\theta\\ w\cos\theta\end{pmatrix}
=\begin{pmatrix}-4(\gamma_y+\kappa_z)&\Omega\\ -\Omega&-4\gamma_y\end{pmatrix}
\begin{pmatrix}w\sin\theta\\ w\cos\theta\end{pmatrix}.
\label{SM:eq:Sbloch}
\end{equation}
Multiplying the two rows by $\sin\theta$ and $\cos\theta$ and adding them gives $\dot w$, while multiplying them by $\cos\theta$ and $-\sin\theta$ and adding them gives $w\dot\theta$, and so
\begin{equation}
\dot\theta=\Omega-2\kappa_z\sin2\theta,\qquad
\dot w=-4w\big(\gamma_y+\kappa_z\sin^2\theta\big).
\label{SM:eq:Swtheta}
\end{equation}
As $\gamma_y$ appears in both diagonal elements equally, the driving noise factorizes from the solution as $e^{-4\int_0^t\gamma_y(t')\mathrm{d}t'}$, while the remaining matrix at $\gamma_y=0$ has eigenvalues $-2\kappa_z\pm i\mu$, by which one finds
\begin{equation}
w\sin\theta=w(0)\,e^{-D(t)}\,\frac{\Omega}{\mu}\sin\mu t,\qquad
w\cos\theta=w(0)\,e^{-D(t)}\Big[\cos\mu t+\frac{2\kappa_z}{\mu}\sin\mu t\Big],
\label{SM:eq:Sclosed}
\end{equation}
with $\mu=\sqrt{\Omega^2-4\kappa_z^2}$ and $D(t)=\kappa_y\big[t-\tau_c(1-e^{-t/\tau_c})\big]+2\kappa_zt$.

For $\rf=\ket{+}\bra{+}$ and $A=\sigma_z$, with $\sigma_z\ket{+}=\ket{-}$, the matrix elements $\bra{+}\sigma_x\ket{+}=\bra{-}\sigma_z\ket{+}=1$ and $\bra{+}\sigma_z\ket{+}=\bra{-}\sigma_x\ket{+}=0$ give $\bra{+}\rs\ket{+}=(1+w\sin\theta)/2$ and $\bra{-}\rs\ket{+}=w\cos\theta/2$. The overlap and the weak value then read $\Tr[\rs\rf]=\bra{+}\rs\ket{+}$ and $\Aw=\bra{+}\sigma_z\rs\ket{+}/\bra{+}\rs\ket{+}=\bra{-}\rs\ket{+}/\bra{+}\rs\ket{+}$, and inserting Eq.~\eqref{SM:eq:Sbloch} into $\mathrm{d}\Aw/\mathrm{d}t=\big[(1+w\sin\theta)\tfrac{\mathrm{d}}{\mathrm{d}t}(w\cos\theta)-w\cos\theta\,\tfrac{\mathrm{d}}{\mathrm{d}t}(w\sin\theta)\big]/(1+w\sin\theta)^2$, one finds
\begin{equation}
\Tr[\rs\rf]=\frac{1+w\sin\theta}{2},\qquad
\Aw=\frac{w\cos\theta}{1+w\sin\theta},\qquad
\frac{\mathrm{d}\Aw}{\mathrm{d}t}=-\frac{w\big[\Omega\,(w+\sin\theta)+4\cos\theta\,(\gamma_y-\kappa_z w\sin\theta)\big]}{(1+w\sin\theta)^2}.
\label{SM:eq:SAwqubit}
\end{equation}
From Eq.~\eqref{SM:eq:Swtheta}, the pre-selected state evolves as
\begin{equation}
\dot{\rho}_s=\frac{\dot w}{2}\big(\sin\theta\,\sigma_x+\cos\theta\,\sigma_z\big)+\frac{w\dot\theta}{2}\big(\cos\theta\,\sigma_x-\sin\theta\,\sigma_z\big).
\label{SM:eq:Sdotrho}
\end{equation}
In the eigenbasis of $\rs$, with $\ket{1}$ and $\ket{2}$ the eigenvectors of $\sin\theta\,\sigma_x+\cos\theta\,\sigma_z$ with eigenvalues $+1$ and $-1$ and $p_{1,2}=(1\pm w)/2$, the first term is diagonal with $\dot p_{1,2}=\pm\dot w/2$. The second term is off-diagonal, as $\cos\theta\,\sigma_x-\sin\theta\,\sigma_z$ anticommutes with $\sin\theta\,\sigma_x+\cos\theta\,\sigma_z$. Inserting $\ket{1}\bra{1}$ and $\ket{2}\bra{2}=\tfrac12\big[\id\pm(\sin\theta\,\sigma_x+\cos\theta\,\sigma_z)\big]$ and $p_1+p_2=1$ into Eq.~\eqref{SM:eq:LCLI} gives
\begin{equation}
L_I=\frac{\dot w}{1-w^2}\big(\sin\theta\,\sigma_x+\cos\theta\,\sigma_z-w\,\id\big),\qquad
L_C=w\dot\theta\,\big(\cos\theta\,\sigma_x-\sin\theta\,\sigma_z\big),
\label{SM:eq:SLqubit}
\end{equation}
changing only $w$ and only $\theta$, respectively, and Eq.~\eqref{SM:eq:FCFIsplit} gives
\begin{equation}
\Fisher_C=w^2\big(\Omega-2\kappa_z\sin2\theta\big)^2,\qquad
\Fisher_I=\frac{16w^2\big(\gamma_y+\kappa_z\sin^2\theta\big)^2}{1-w^2}.
\label{SM:eq:SFqubit}
\end{equation}
As $\Aw$ depends on $\rs$ only through $w$ and $\theta$, the rates of Eq.~\eqref{SM:eq:SLDcohincSplit} reduce to partial derivatives,
\begin{eqnarray}
\dot A_{w,C}&=&\frac{\partial\Aw}{\partial\theta}\,\dot\theta
=-\frac{w\,(w+\sin\theta)\,(\Omega-2\kappa_z\sin2\theta)}{(1+w\sin\theta)^2},
\nonumber\\
\dot A_{w,I}&=&\frac{\partial\Aw}{\partial w}\,\dot w
=-\frac{4w\cos\theta\,(\gamma_y+\kappa_z\sin^2\theta)}{(1+w\sin\theta)^2}.
\label{SM:eq:SAwCI}
\end{eqnarray}
For $\delta\!\Aw=\sigma_z-\Aw\id$ with real $\Aw$, one has $\delta\!\Aw^{\dagger}\delta\!\Aw=(1+\Aw^2)\id-2\Aw\sigma_z$, and the post-selected dispersion follows as $\Dpost^2=\Tr[\rf\,\delta\!\Aw^{\dagger}\delta\!\Aw]=1+\Aw^2$. Equations~\eqref{SM:eq:SLDbound} and~\eqref{SM:eq:SLDcohincPart} then become
\begin{equation}
|\dot A_{w,X}|\leq\frac{\sqrt{\Fisher_X}}{1+w\sin\theta}\,\Dpost,
\label{SM:eq:SAwbounds}
\end{equation}
with $X=C,I$, and $\Fisher_C+\Fisher_I$ for the full rate. At the minima of the overlap, $\sin\theta=-1$, one has $\Aw=0$ and $\Dpost=1$, where the coherent rate reaches its bound.
Finally, we verify the validity of the bound by directly upper estimating the coherent and incoherent rates of Eq.~\eqref{SM:eq:SAwCI}. As $(1+w\sin\theta)^2-(w+\sin\theta)^2=(1-w^2)\cos^2\theta\geq0$ and $(1+w\sin\theta)^2-(1-w^2)\cos^2\theta=(w+\sin\theta)^2\geq0$, one has $|w+\sin\theta|\leq1+w\sin\theta$ and $\sqrt{1-w^2}\,|\cos\theta|\leq1+w\sin\theta$, while $\Dpost=\sqrt{1+\Aw^2}\geq1$. Thus
\begin{eqnarray}
|\dot A_{w,C}|&=&\frac{w\,|w+\sin\theta|\,|\Omega-2\kappa_z\sin2\theta|}{(1+w\sin\theta)^2}
\leq\frac{w\,|\Omega-2\kappa_z\sin2\theta|}{1+w\sin\theta}
\leq\frac{w\,|\Omega-2\kappa_z\sin2\theta|}{1+w\sin\theta}\,\Dpost,
\nonumber\\
|\dot A_{w,I}|&=&\frac{4w\,|\cos\theta|\,(\gamma_y+\kappa_z\sin^2\theta)}{(1+w\sin\theta)^2}
\leq\frac{4w\,(\gamma_y+\kappa_z\sin^2\theta)}{\sqrt{1-w^2}\,(1+w\sin\theta)}
\leq\frac{4w\,(\gamma_y+\kappa_z\sin^2\theta)}{\sqrt{1-w^2}\,(1+w\sin\theta)}\,\Dpost,
\label{SM:eq:SAwdirect}
\end{eqnarray}
where the right-hand sides are the bounds of Eq.~\eqref{SM:eq:SAwbounds} with $\Fisher_C$ and $\Fisher_I$ of Eq.~\eqref{SM:eq:SFqubit}.

\subsection{Driving and frequency noise}
\label{SM:sm:qubitWVspecial}
For the driving noise alone, $\kappa_z=0$, one has $\theta=\Omega t$, $\Fisher_C=\Omega^2w^2$ and $\Fisher_I=16\gamma_y^2w^2/(1-w^2)$, and Eqs.~\eqref{SM:eq:SAwCI} and~\eqref{SM:eq:SAwbounds} reduce to
\begin{eqnarray}
\dot A_{w,C}&=&-\frac{\Omega w\,(w+\sin\Omega t)}{(1+w\sin\Omega t)^2},\qquad
|\dot A_{w,C}|\leq\frac{\Omega w}{1+w\sin\Omega t}\,\Dpost,
\nonumber\\
\dot A_{w,I}&=&-\frac{4\gamma_y w\cos\Omega t}{(1+w\sin\Omega t)^2},\qquad
|\dot A_{w,I}|\leq\frac{4\gamma_y w}{\sqrt{1-w^2}\,(1+w\sin\Omega t)}\,\Dpost.
\label{SM:eq:SAwky}
\end{eqnarray}
For the frequency noise alone, $\kappa_y=0$, with $\Fisher_C=w^2(\Omega-2\kappa_z\sin2\theta)^2$ and $\Fisher_I=16\kappa_z^2w^2\sin^4\theta/(1-w^2)$, one finds
\begin{eqnarray}
\dot A_{w,C}&=&-\frac{w\,(w+\sin\theta)\,(\Omega-2\kappa_z\sin2\theta)}{(1+w\sin\theta)^2},\qquad
|\dot A_{w,C}|\leq\frac{w\,|\Omega-2\kappa_z\sin2\theta|}{1+w\sin\theta}\,\Dpost,
\nonumber\\
\dot A_{w,I}&=&-\frac{4\kappa_z w\cos\theta\sin^2\theta}{(1+w\sin\theta)^2},\qquad
|\dot A_{w,I}|\leq\frac{4\kappa_z w\sin^2\theta}{\sqrt{1-w^2}\,(1+w\sin\theta)}\,\Dpost,
\label{SM:eq:SAwkz}
\end{eqnarray}
where the incoherent part vanishes at $\theta=0$.

\section{Purity in the driven dissipative qubit}
\label{SM:sm:qubitP}

\subsection{Purity and its bounds}
\label{SM:sm:qubitPgen}
For the same setup, with $\rf^2=\rf$ the purity reduces to $P_{sf}=\bra{+}\rs^2\ket{+}/\bra{+}\rs\ket{+}^2$. Inserting $\id=\ket{+}\bra{+}+\ket{-}\bra{-}$ into the numerator and using Eq.~\eqref{SM:eq:SAwqubit} one finds
\begin{equation}
P_{sf}=1+\frac{|\bra{-}\rs\ket{+}|^2}{\bra{+}\rs\ket{+}^2}
=\frac{1+w^2+2w\sin\theta}{(1+w\sin\theta)^2}=1+\Aw^2,
\label{SM:eq:SPqubit}
\end{equation}
and so $\dot P_{sf,X}=2\Aw\dot A_{w,X}$,
\begin{equation}
\dot P_{sf,C}=-\frac{2w^2\cos\theta\,(w+\sin\theta)\,(\Omega-2\kappa_z\sin2\theta)}{(1+w\sin\theta)^3},\qquad
\dot P_{sf,I}=-\frac{8w^2\cos^2\theta\,(\gamma_y+\kappa_z\sin^2\theta)}{(1+w\sin\theta)^3}.
\label{SM:eq:SPCI}
\end{equation}
For the structured bound of Eq.~\eqref{SM:eq:SLDPtwoCS}, with $B_{sf}=\{\rs,\rf\}$, one finds
\begin{equation}
(\Delta_{\rs}B_{sf})^2=\tfrac14\big(1+2w\sin\theta+w^2\cos^2\theta-2w^3\sin\theta-w^4\big),\qquad
(\Delta_{\rs}\rf)^2=\tfrac14\big(1-w^2\sin^2\theta\big),
\label{SM:eq:SDBqubit}
\end{equation}
giving
\begin{eqnarray}
|\dot P_{sf,X}|&\leq&\frac{2\sqrt{\Fisher_X}}{1+w\sin\theta}\left[\frac{2\,\Delta_{\rs}B_{sf}}{1+w\sin\theta}+2P_{sf}\,\Delta_{\rs}\rf\right]\nonumber\\
&\leq&\frac{4\sqrt{\Fisher_X}}{1+w\sin\theta}\sqrt{P_{sf}}\big(1+\sqrt{P_{sf}}\big)=\frac{4\sqrt{\Fisher_X}}{1+w\sin\theta}\frac{\sqrt{1+w^2+2w\sin\theta}}{|1+w\sin\theta|}\left(1+\frac{\sqrt{1+w^2+2w\sin\theta}}{|1+w\sin\theta|}\right),
\label{SM:eq:SPbounds}
\end{eqnarray}
where the second form is Eq.~\eqref{SM:eq:SLDPbound} with $\opnorm{\rf}=1$, used in the End Matter. Finally, we verify the validity of the bound by directly upper estimating the purity rates of Eq.~\eqref{SM:eq:SPCI} as well. With the same two inequalities as for the weak value, one finds
\begin{eqnarray}
|\dot P_{sf,C}|&=&\frac{2w^2|\cos\theta|\,|w+\sin\theta|\,|\Omega-2\kappa_z\sin2\theta|}{(1+w\sin\theta)^3}
\leq\frac{2w\,|\Omega-2\kappa_z\sin2\theta|}{1+w\sin\theta}\,|\Aw|,
\nonumber\\
|\dot P_{sf,I}|&=&\frac{8w^2\cos^2\theta\,(\gamma_y+\kappa_z\sin^2\theta)}{(1+w\sin\theta)^3}
\leq\frac{8w\,(\gamma_y+\kappa_z\sin^2\theta)}{\sqrt{1-w^2}\,(1+w\sin\theta)}\,|\Aw|,
\label{SM:eq:SPdirect}
\end{eqnarray}
with $|\Aw|=w|\cos\theta|/(1+w\sin\theta)$. Equations~\eqref{SM:eq:SAwqubit} and~\eqref{SM:eq:SDBqubit} give $(2\Delta_{\rs}B_{sf})^2=(1+w\sin\theta)^2\big[\Aw^2+(1-w^2)P_{sf}\big]$, and together with $2\Delta_{\rs}\rf\leq1$ the last factor is bounded as
\begin{equation}
|\Aw|\leq\frac{2\,\Delta_{\rs}B_{sf}}{1+w\sin\theta}+2P_{sf}\,\Delta_{\rs}\rf\leq\sqrt{\Aw^2+P_{sf}}+P_{sf}\leq2\sqrt{P_{sf}}\big(1+\sqrt{P_{sf}}\big).
\label{SM:eq:SPdirectA}
\end{equation}
Inserting Eq.~\eqref{SM:eq:SPdirectA} into Eq.~\eqref{SM:eq:SPdirect} recovers both forms of Eq.~\eqref{SM:eq:SPbounds} with $\Fisher_C$ and $\Fisher_I$ of Eq.~\eqref{SM:eq:SFqubit}.

\subsection{Driving and frequency noise}
\label{SM:sm:qubitPspecial}
For the driving noise alone, $\kappa_z=0$, Eqs.~\eqref{SM:eq:SPCI} and~\eqref{SM:eq:SPbounds} reduce to
\begin{eqnarray}
\dot P_{sf,C}&=&-\frac{2\Omega w^2\cos\Omega t\,(w+\sin\Omega t)}{(1+w\sin\Omega t)^3},\qquad
|\dot P_{sf,C}|\leq\frac{4\Omega w}{1+w\sin\Omega t}\sqrt{P_{sf}}\big(1+\sqrt{P_{sf}}\big),
\nonumber\\
\dot P_{sf,I}&=&-\frac{8\gamma_y w^2\cos^2\Omega t}{(1+w\sin\Omega t)^3},\qquad
|\dot P_{sf,I}|\leq\frac{16\gamma_y w}{\sqrt{1-w^2}\,(1+w\sin\Omega t)}\sqrt{P_{sf}}\big(1+\sqrt{P_{sf}}\big),
\label{SM:eq:SPky}
\end{eqnarray}
while for the frequency noise alone, $\kappa_y=0$,
\begin{eqnarray}
\dot P_{sf,C}&=&-\frac{2w^2\cos\theta\,(w+\sin\theta)\,(\Omega-2\kappa_z\sin2\theta)}{(1+w\sin\theta)^3},\qquad
|\dot P_{sf,C}|\leq\frac{4w\,|\Omega-2\kappa_z\sin2\theta|}{1+w\sin\theta}\sqrt{P_{sf}}\big(1+\sqrt{P_{sf}}\big),
\nonumber\\
\dot P_{sf,I}&=&-\frac{8\kappa_z w^2\cos^2\theta\sin^2\theta}{(1+w\sin\theta)^3},\qquad
|\dot P_{sf,I}|\leq\frac{16\kappa_z w\sin^2\theta}{\sqrt{1-w^2}\,(1+w\sin\theta)}\sqrt{P_{sf}}\big(1+\sqrt{P_{sf}}\big).
\label{SM:eq:SPkz}
\end{eqnarray}

\endgroup
\end{document}